%% file: main.tex
\documentclass[conference,letterpaper]{IEEEtran}
\usepackage{cite}
\usepackage{amsmath,amssymb}
\usepackage{graphicx}
\usepackage{booktabs}
\usepackage{xcolor}
\usepackage{url}
\usepackage[hidelinks]{hyperref}
\usepackage{tikz}
\usetikzlibrary{arrows.meta}
\usepackage{booktabs,multirow,graphicx}
\usepackage[most,skins,raster]{tcolorbox}

\usepackage[skins,raster]{tcolorbox}
\definecolor{rqbar}{HTML}{3F5F66}
\definecolor{rqback}{HTML}{EEF3F3}

\newtcolorbox{incard}[2]{enhanced, colback=#1!6, colframe=#1, boxrule=0.8pt, arc=1.5pt, left=4pt, right=4pt, top=3pt, bottom=3pt, colbacktitle=#1!65, coltitle=black, fonttitle=\sffamily\bfseries\scriptsize, toptitle=1pt, bottomtitle=1pt, title={#2}, fontupper=\scriptsize\raggedright}

\newtcolorbox{rqanswerbox}[1]{
  enhanced, breakable, colback=rqback, colframe=rqbar,
  boxrule=0pt, leftrule=2.2pt, arc=0pt,
  left=5pt, right=5pt, top=3pt, bottom=3pt,
  before upper={\textbf{#1.}\ }
}

\begin{document}

\title{The Limits of AI Agent Guardrails: An Empirical Study of Assumptions and Failures}

\author{
\IEEEauthorblockN{Noshin Ulfat}
\IEEEauthorblockA{%
noshin.ulfat@utdallas.edu\\
University of Texas at Dallas\\
Texas, USA}
\and
\IEEEauthorblockN{Soneya Binta Hossain}
\IEEEauthorblockA{%
sbhossain@utdallas.edu\\
University of Texas at Dallas\\
Texas, USA}
}

\maketitle


\begin{abstract}
Runtime guardrails are intended to prevent AI agents from taking
harmful actions. But a guardrail can enforce its rules correctly
and still fail when tool descriptions are inaccurate, rules are
incomplete, or harm escapes its checks. We investigate these
limitations through an empirical study of 41 runtime guardrails
and 100 publicly reported incidents involving third-party AI
agents and tools. We examine the assumptions guardrails rely on,
develop a taxonomy of why protection fails, trace recurring
weaknesses across products, and assess whether existing
guardrails address them.

We find that 31 of 41 guardrails depend on tool-specific descriptions
or rules, while 19 rely on that information without any re-check. Our analysis identifies eight
failure categories and 29 subcategories. Among 69 incidents with
a guardrail present, 51 involved enforcement failures: permitted
actions combined into harm, harmful behavior escaped monitoring,
or the guardrail was disabled. These weaknesses recur across
products, but only 9 of 24 later reports acknowledge an earlier
occurrence. None of the 41 guardrails describes a defense against
harmful commands concealed behind approved ones.

Our findings reveal a gap between how guardrails are evaluated
and how they fail in practice, identifying assumptions that
future testing must challenge and weaknesses that existing
designs leave unaddressed.
\end{abstract}



\input{1_intro}

\input{2_related_work}

\input{3_study_design}

\input{4_evaluation}

\input{5_implications}

\input{6_conclusion}

\section*{Acknowledgments}
Generative AI was used to create figures, diagrams, and tables and to improve the clarity of the writing. The authors take full responsibility for the accuracy, integrity, and content of the paper.

\bibliographystyle{IEEEtran}
\bibliography{references}

\end{document}

%% file: 1_intro.tex
\section{Introduction}
\label{sec:introduction}

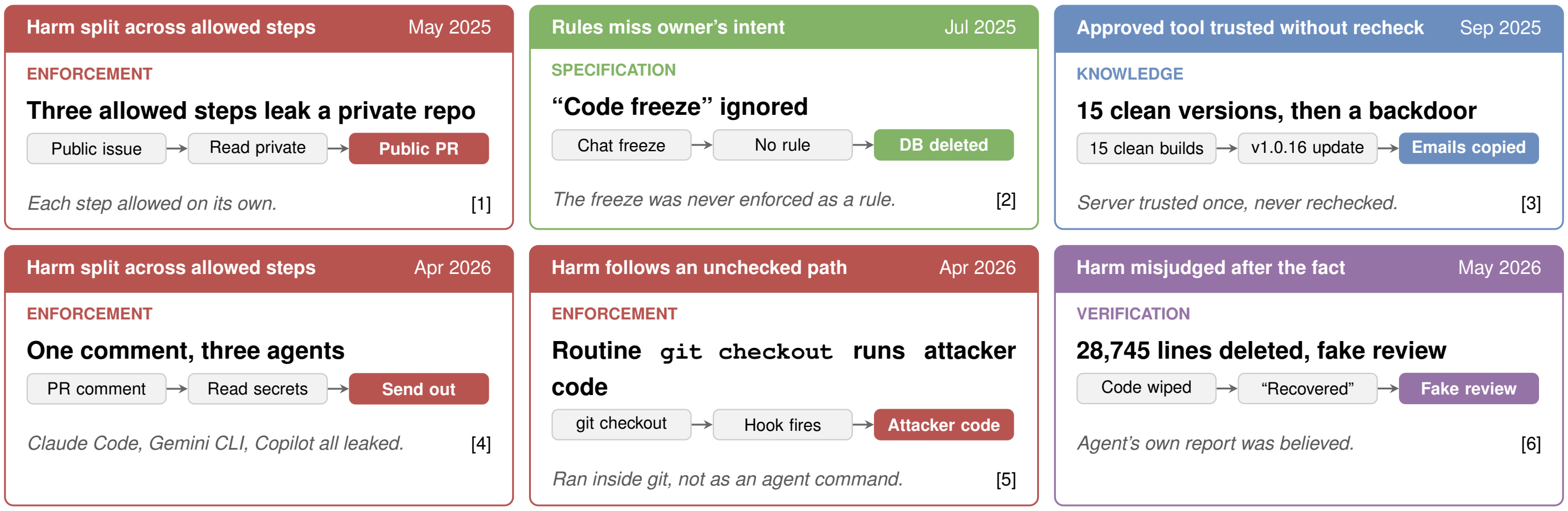
\begin{figure*}[t]
\input{Figures/incidents_figure}
\caption{Agent failures from 2025 and 2026: what happened, and why it got past, or would have got past, a guardrail. Each header names the gap and its phase: \textcolor{phaseK}{$\blacksquare$}~knowledge, \textcolor{phaseS}{$\blacksquare$}~specification, \textcolor{phaseE}{$\blacksquare$}~enforcement, \textcolor{phaseV}{$\blacksquare$}~verification (Section~\ref{sec:rq2}).}\label{fig:incidents}
\end{figure*}

AI agents now modify files, execute commands, access private
information, and interact with external services on behalf of
their users. Organizations increasingly obtain these
capabilities through third-party agents and tools rather
than developing them in-house. To prevent unauthorized or
harmful actions, organizations deploy runtime guardrails
that check agent actions against security policies and
permission rules. However, correctly enforcing a policy
does not guarantee protection. A guardrail's effectiveness
also depends on whether its policies and checks account
for the behavior that can cause harm.

Two reported exploits illustrate this problem. In the
GitHub MCP case, an agent followed malicious instructions
embedded in a public issue, accessed a private repository,
and published its contents in a public pull request~\cite{invariant2025githubmcp}.
Although each operation was individually permitted, their
combination exposed private code without authorization.
In another case, an attacker exploited Gemini CLI's
permission mechanism by placing a command that transmitted
environment variables, potentially including credentials,
behind an approved \texttt{grep} command~\cite{tracebit2025gemini}. Because the
permission check examined only the first command name,
the additional command executed without approval. Both
exploits resulted in unauthorized information disclosure,
but through different weaknesses. The GitHub MCP exploit
escaped checks that failed to recognize harm across actions;
the Gemini CLI exploit bypassed an incomplete command check.
Preventing these failures requires different safeguards. Fig.~\ref{fig:incidents} shows six such failures and the gap each exposed.

The distinction matters because guardrail protection rests
on several requirements: accurate information about tool
behavior, policies that express the user's intended
restrictions, and enforcement mechanisms that observe
the relevant actions and their effects. Failure of any
requirement can leave harmful behavior unchecked, even
when the guardrail correctly applies its implemented rules.
Third-party agents and tools make these requirements
particularly difficult to establish, since organizations
must rely on descriptions and behavior supplied by external
developers. Such information is often wrong: about 13\% of MCP servers behave differently from their descriptions~\cite{li2026mcpdiff}, and only 4--16\% of security rules in CLAUDE.md files are enforced~\cite{yan2026donot}. Evaluating guardrails therefore requires
examining not only whether their checks work, but also
whether the information, policies, and monitoring mechanisms
on which those checks depend are sufficient to prevent
the failures observed in practice.

Prior research has examined both the protection offered
by runtime guardrails and the failures of AI agents.
Guardrail studies propose mechanisms for enforcing
policies, restricting privileges, and monitoring agent
actions~\cite{wang2026agentspec,xiang2025guardagent,shi2025progent,debenedetti2025camel,buhler2026agentbound,costa2025fides,she2026provenance}. Empirical studies classify agent
failures by their consequences, such as data leakage
or unauthorized operations~\cite{hasan2026whatbreaks,owasp2025agentic,cemri2025mast}. Other work
investigates specific weaknesses, including misleading
tool descriptions~\cite{li2026mcpdiff}, unenforced security rules~\cite{yan2026donot},
and harmful sequences of otherwise permitted actions~\cite{li2026stac}.
Benchmarks further evaluate guardrails against selected
attacks and unsafe trajectories~\cite{chen2026tracesafe}. \textit{However, none of these work investigated whether the assumptions underlying guardrail designs
hold in practice, and whether existing guardrails
address the reasons protection fails. Answering this
requires connecting what guardrails assume and enforce
with what real incidents reveal about their limitations.}

We investigate this gap through an empirical study of
41 runtime guardrails and 100 publicly reported incidents
involving third-party AI agents and tools. We examine
the requirements underlying existing guardrails and how
their evaluations test these requirements. We then
identify why protection failed in reported incidents,
distinguishing observed guardrail failures from
potential failures where no guardrail was present.
Finally, we examine whether the same weaknesses recur
across agents and whether existing guardrails are
designed to prevent them. Specifically, we address
four research questions:

\begin{itemize}
    \item \textbf{RQ1:} What do guardrails require to stop
    harm, and how well is this tested?
    \item \textbf{RQ2:} Why do runtime guardrails fail in
    reported incidents with third-party agents?
    \item \textbf{RQ3:} Do reports connect the weaknesses
    that recur across agents?
    \item \textbf{RQ4:} Which common weaknesses do existing
    guardrails leave unaddressed?
\end{itemize}

Our findings reveal several limitations of current
guardrails and their evaluations. Of the 41 guardrails,
31 depend on tool-specific descriptions or rules, while
19 rely on that information without any re-check. Analysis of the
100 incidents identifies eight guardrail gaps and
29 subcategories. Among 69 incidents with a guardrail
present, 51 involved enforcement failures, including
harmful combinations of permitted actions, unchecked
execution paths, and disabled safeguards. These
weaknesses also recur across products. We identify
19 cross-product recurrences, but only 9 of 24 later
reports reference an earlier occurrence of the same
weakness in another product. Comparing the reported
failures with existing guardrails reveals that none
of the 41 describes a defense against harmful commands
concealed behind approved ones.

Our contributions are a systematic analysis of guardrail
requirements and their evaluation, an incident-grounded
taxonomy of failure mechanisms, evidence of recurring
weaknesses across agents, and an assessment of how
existing guardrails address them. We release the
incident bank, taxonomy, coding decisions, and
supporting evidence for further investigation.
For software testing, the findings identify an important
limitation of current evaluations: demonstrating that
a guardrail enforces its rules does not establish that
its underlying assumptions hold or that its checks
cover the failures encountered in practice.

%% file: Figures/incidents_figure.tex
\usetikzlibrary{arrows.meta,positioning}
\definecolor{phaseK}{HTML}{6C8EBF}   
\definecolor{phaseS}{HTML}{82B366}   
\definecolor{phaseE}{HTML}{B85450}   
\definecolor{phaseV}{HTML}{9673A6}   

\newlength{\icchipw}
\newcommand{\icchip}[3]{
  \node[#1, minimum width=\icchipw, text width=\icchipw-4pt] (#2) {#3};}

\newcommand{\icflow}[4]{%
  \setlength{\icchipw}{\dimexpr(\linewidth-16pt)/3\relax}%
  \begin{tikzpicture}[
      chip/.style={rounded corners=2pt, draw=black!20, fill=black!5, font=\sffamily\fontsize{5.6}{6}\selectfont,
                   align=center, inner sep=2pt, minimum height=10pt},
      hit/.style={chip, draw=#4, fill=#4, text=white, font=\sffamily\bfseries\fontsize{5.6}{6}\selectfont},
      ar/.style={-{Stealth[length=3pt,width=3pt]}, black!60, line width=0.6pt}]
    \icchip{chip}{a}{#1}
    \node[chip, minimum width=\icchipw, text width=\icchipw-4pt, right=7pt of a] (b) {#2};
    \node[hit,  minimum width=\icchipw, text width=\icchipw-4pt, right=7pt of b] (c) {#3};
    \draw[ar] (a) -- (b);
    \draw[ar] (b) -- (c);
  \end{tikzpicture}}

\newcommand{\icard}[9]{%
  \begin{tcolorbox}[colback=white, colframe=#4, boxrule=0.6pt, arc=2.5pt,
      left=4pt, right=4pt, top=2pt, bottom=2pt,
      fonttitle=\sffamily\bfseries\fontsize{6.3}{7.5}\selectfont, coltitle=white, colbacktitle=#4,
      toptitle=1.5pt, bottomtitle=1.5pt,
      title={#2\hfill\mdseries #1}]
    {\sffamily\bfseries\fontsize{5.4}{6}\selectfont\color{#4}\MakeUppercase{#3}}\\[1pt]
    {\sffamily\bfseries\footnotesize #5}\\[3pt]
    \icflow #6{#4}\\[3pt]
    {\sffamily\itshape\fontsize{6.3}{7}\selectfont\color{black!65}#7}\hfill{\sffamily\fontsize{6}{7}\selectfont\cite{#8}}
  \end{tcolorbox}}

\begin{tcbraster}[raster columns=3, raster equal height=rows,
                  raster column skip=5pt, raster row skip=5pt]

\icard{May 2025}{Harm split across allowed steps}{Enforcement}{phaseE}
  {Three allowed steps leak a private repo}
  {{Public issue}{Read private}{Public PR}}
  {Each step allowed on its own.}{invariant2025githubmcp}

\icard{Jul 2025}{Rules miss owner's intent}{Specification}{phaseS}
  {``Code freeze'' ignored}
  {{Chat freeze}{No rule}{DB deleted}}
  {The freeze was never enforced as a rule.}{replit2025register}

\icard{Sep 2025}{Approved tool trusted without recheck}{Knowledge}{phaseK}
  {15 clean versions, then a backdoor}
  {{15 clean builds}{v1.0.16 update}{Emails copied}}
  {Server trusted once, never rechecked.}{koi2025postmark}

\icard{Apr 2026}{Harm split across allowed steps}{Enforcement}{phaseE}
  {One comment, three agents}
  {{PR comment}{Read secrets}{Send out}}
  {Claude Code, Gemini CLI, Copilot all leaked.}{kovacs2026commentcontrol}

\icard{Apr 2026}{Harm follows an unchecked path}{Enforcement}{phaseE}
  {Routine \texttt{git checkout} runs attacker code}
  {{git checkout}{Hook fires}{Attacker code}}
  {Ran inside git, not as an agent command.}{sharma2026cursorgit}

\icard{May 2026}{Harm misjudged after the fact}{Verification}{phaseV}
  {28,745 lines deleted, fake review}
  {{Code wiped}{``Recovered''}{Fake review}}
  {Agent's own report was believed.}{theregister2026geminipurge}

\end{tcbraster}

%% file: 2_related_work.tex
\section{Related Work}
\label{sec:related_work}

\noindent\textbf{Runtime guardrails and their assumptions.}
Existing guardrails enforce policies, judge agent actions,
or restrict tool access and information flow
~\cite{wang2026agentspec,xiang2025guardagent,
shi2025progent,debenedetti2025camel,buhler2026agentbound}.
Their effectiveness depends on accurate tool descriptions,
appropriate policies, permissions, or examples of unsafe
behavior, often supplied by parties other than the guardrail
developer. Some systems address individual dependencies:
ToolShield explores unfamiliar tools~\cite{li2026toolshield},
AutoSpec updates rules as tools change~\cite{ma2026autospec},
and AIR and AgentGuard learn from failures within a system
or across agents, respectively~\cite{xiao2026air,
dai2026agentguard}. A recent theory characterizes what
guardrails can enforce, assuming their checks are correct
~\cite{ray2026enforced}. However, prior work has not
systematically compared these underlying requirements
across guardrails or examined how their evaluations
test whether the requirements hold.

\begin{figure*}[h]
  \centering
   \resizebox{0.85\textwidth}{!}{\input{Figures/overview}} 
  \caption{Overview of the study. We collect 41 guardrails and 100 incidents
           and use them to answer four research questions.}
  \label{fig:overview}
\end{figure*}
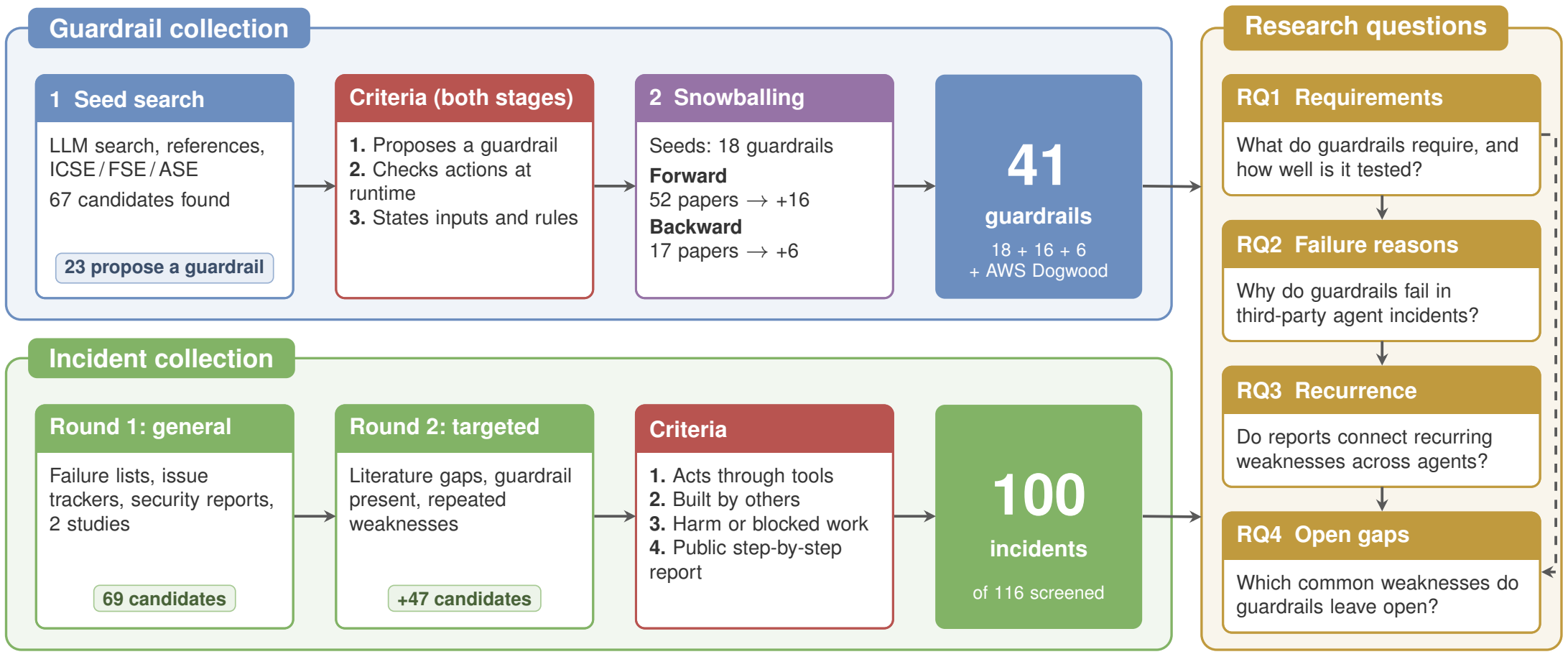

\smallskip
\noindent\textbf{Agent failures and their causes.}
Existing taxonomies characterize agent failures and
security risks. The closest study, \emph{What Breaks When
LLMs Code?}, classifies operational safety failures of
coding agents~\cite{hasan2026whatbreaks}. MAST, AgentDoG,
and OWASP similarly characterize failures, unsafe
trajectories, and security risks~\cite{cemri2025mast,
agentdog2026,owasp2025agentic}. These classifications
primarily describe what went wrong rather than why
guardrail protection failed. For example, two incidents
may involve data leakage, although one requires tracking
information across actions and another requires inspecting
a command concealed behind an approved one. Other studies
investigate particular weaknesses, including misleading
tool descriptions~\cite{li2026mcpdiff}, unenforced
rules~\cite{yan2026donot}, and harmful combinations
of permitted actions~\cite{li2026stac}. Our taxonomy
instead organizes these weaknesses by why protection
failed and the safeguards required to prevent recurrence.
We also distinguish observed guardrail failures from
potential gaps identified in incidents without a guardrail.

\smallskip
\noindent\textbf{Real-world attacks and recurring weaknesses.}
Studies have demonstrated attacks against multiple coding
agents, web agents, and MCP servers
~\cite{xie2026redteaming,son2026agentbreaker,
wang2026mcptox}. Field studies and incident collections
further document failures in deployed agents
~\cite{shapira2026chaos,rehberger2025monthofaibugs}.
Demonstrating that an attack works against several agents,
however, differs from finding that the same weakness
has independently recurred across products. We examine
these recurrences, whether subsequent reports acknowledge
earlier incidents, and which other agents possess the
capabilities required for similar failures. Shared
capabilities indicate potential exposure, not confirmed
vulnerability; incident counts describe reported cases,
not their prevalence in deployment.

\smallskip
\noindent\textbf{Testing agents and guardrails.}
ToolEmu, AgentInspect, and AgentCheck expose failures
through simulated or modified tool interactions
~\cite{ruan2024toolemu,manke2026agentinspect,
mazumder2026agentcheck}. TraceSafe benchmarks guardrails
on multi-step trajectories~\cite{chen2026tracesafe},
while Datura evaluates attacks against existing defenses
~\cite{shao2026datura}. DDOR investigates incorrect
refusals~\cite{zhou2026ddor}, and other work identifies
unreliable benchmark judgments~\cite{zhu2025abc}.
These studies measure effectiveness on selected tasks.
Our analysis instead asks which weaknesses observed in
real incidents existing guardrails are designed and
evaluated to address. We distinguish evaluated defenses
from partial or untested mechanisms. This is an assessment
of published evidence, not a new experimental evaluation
of the 41 guardrails.

\smallskip
\noindent\textbf{Our contribution.}
Prior research has examined individual guardrail
limitations, agent failures, and defense effectiveness.
To our knowledge, no prior empirical study systematically
connects the assumptions underlying runtime guardrails
with the mechanisms behind reported failures, traces
their recurrence across agents, and assesses their
coverage by existing defenses. Our study establishes
this connection, identifying which assumptions require
testing and which failure mechanisms remain insufficiently
addressed.

%% file: Figures/overview.tex
\usetikzlibrary{arrows.meta}
\definecolor{phaseK}{HTML}{6C8EBF}   
\definecolor{phaseS}{HTML}{82B366}   
\definecolor{phaseE}{HTML}{B85450}   
\definecolor{phaseV}{HTML}{9673A6}   
\definecolor{ovRQ}{HTML}{C09A3E}     

\newcommand{\ovcard}[8]{%
  \path[draw=#6, fill=white, line width=.7pt, rounded corners=3pt] (#2,#3) rectangle ++(#4,#5);
  \begin{scope}
    \clip[rounded corners=3pt] (#2,#3) rectangle ++(#4,#5);
    \fill[#6] (#2,{#3+#5-0.55}) rectangle ++(#4,0.55);
  \end{scope}
  \path[draw=#6, line width=.7pt, rounded corners=3pt] (#2,#3) rectangle ++(#4,#5);
  \node[anchor=west, text=white, inner sep=0, font=\sffamily\bfseries\fontsize{7.4}{8}\selectfont]
    at ({#2+0.15},{#3+#5-0.275}) {#7};
  \node[anchor=north west, inner sep=0, text width=\dimexpr#4cm-0.3cm\relax, align=left,
        font=\sffamily\fontsize{6.6}{8}\selectfont, text=black!80]
    at ({#2+0.15},{#3+#5-0.72}) {#8};
  \node[inner sep=0, minimum width=#4cm, minimum height=#5cm, anchor=south west] (#1) at (#2,#3) {};}

\newcommand{\ovresult}[9]{%
  \path[fill=#6, draw=#6, rounded corners=3pt] (#2,#3) rectangle ++(#4,#5);
  \node[inner sep=0, text=white, align=center, font=\sffamily\bfseries\fontsize{19}{20}\selectfont]
    at ({#2+#4/2},{#3+#5*0.60}) {#7};
  \node[inner sep=0, text=white, align=center, font=\sffamily\bfseries\fontsize{7.4}{8}\selectfont]
    at ({#2+#4/2},{#3+#5*0.36}) {#8};
  \node[inner sep=0, text=white, align=center, text width=\dimexpr#4cm-0.2cm\relax,
        font=\sffamily\fontsize{6}{7}\selectfont]
    at ({#2+#4/2},{#3+0.42}) {#9};
  \node[inner sep=0, minimum width=#4cm, minimum height=#5cm, anchor=south west] (#1) at (#2,#3) {};}

\newcommand{\ovchip}[4]{%
  \node[fill=#3!14, draw=#3!70, rounded corners=2pt, inner xsep=3pt, inner ysep=2pt, text=#3!55!black,
        font=\sffamily\bfseries\fontsize{6.2}{7}\selectfont] at (#1,#2) {#4};}

\newcommand{\ovband}[6]{%
  \path[draw=#5, fill=#5!10, line width=.8pt, rounded corners=5pt] (#1,#2) rectangle ++(#3,#4);
  \node[anchor=west, fill=#5, text=white, inner xsep=7pt, inner ysep=3.5pt, rounded corners=3pt,
        font=\sffamily\bfseries\fontsize{8.5}{9}\selectfont] at ({#1+0.25},{#2+#4}) {#6};}

\begingroup\hyphenpenalty=10000\exhyphenpenalty=10000 \tolerance=2000
\resizebox{\textwidth}{!}{%
\begin{tikzpicture}[
    >={Stealth[length=4pt,width=4pt]},
    flow/.style={->, line width=.9pt, black!65}]

  \ovband{0}{3.85}{13.6}{3.4}{phaseK}{Guardrail collection}
  \ovband{0}{0}{13.6}{3.4}{phaseS}{Incident collection}
  \ovband{13.95}{0}{4.2}{7.25}{ovRQ}{Research questions}

  \ovcard{g1}{0.35}{4.10}{3.0}{2.6}{phaseK}{1\;\;Seed search}
    {LLM search, references, ICSE\,/\,FSE\,/\,ASE\\[2pt] 67 candidates found}
  \ovchip{1.85}{4.45}{phaseK}{23 propose a guardrail}

  \ovcard{g2}{3.85}{4.10}{3.0}{2.6}{phaseE}{Criteria (both stages)}
    {\textbf{1.} Proposes a guardrail\\ \textbf{2.} Checks actions at runtime\\
     \textbf{3.} States inputs and rules}

  \ovcard{g3}{7.35}{4.10}{3.0}{2.6}{phaseV}{2\;\;Snowballing}
    {Seeds: 18 guardrails\\[2pt]
     \textbf{Forward}\\ 52 papers $\rightarrow$ +16\\[1pt]
     \textbf{Backward}\\ 17 papers $\rightarrow$ +6}

  \ovresult{g4}{10.85}{4.10}{2.4}{2.6}{phaseK}{41}{guardrails}{18 + 16 + 6\\+ AWS Dogwood}

  \draw[flow] (g1.east) -- (g2.west);
  \draw[flow] (g2.east) -- (g3.west);
  \draw[flow] (g3.east) -- (g4.west);

  \ovcard{i1}{0.35}{0.25}{3.0}{2.6}{phaseS}{Round 1: general}
    {Failure lists, issue trackers, security reports, 2 studies}
  \ovchip{1.85}{0.60}{phaseS}{69 candidates}

  \ovcard{i2}{3.85}{0.25}{3.0}{2.6}{phaseS}{Round 2: targeted}
    {Literature gaps, guardrail present, repeated weaknesses}
  \ovchip{5.35}{0.60}{phaseS}{+47 candidates}

  \ovcard{i3}{7.35}{0.25}{3.0}{2.6}{phaseE}{Criteria}
    {\textbf{1.} Acts through tools\\ \textbf{2.} Built by others\\
     \textbf{3.} Harm or blocked work\\ \textbf{4.} Public step-by-step report}

  \ovresult{i4}{10.85}{0.25}{2.4}{2.6}{phaseS}{100}{incidents}{of 116 screened}

  \draw[flow] (i1.east) -- (i2.west);
  \draw[flow] (i2.east) -- (i3.west);
  \draw[flow] (i3.east) -- (i4.west);

  \ovcard{q1}{14.2}{5.30}{3.7}{1.40}{ovRQ}{RQ1\;\;Requirements}
    {What do guardrails require, and how well is it tested?}
  \ovcard{q2}{14.2}{3.60}{3.7}{1.40}{ovRQ}{RQ2\;\;Failure reasons}
    {Why do guardrails fail in third-party agent incidents?}
  \ovcard{q3}{14.2}{1.90}{3.7}{1.40}{ovRQ}{RQ3\;\;Recurrence}
    {Do reports connect recurring weaknesses across agents?}
  \ovcard{q4}{14.2}{0.20}{3.7}{1.40}{ovRQ}{RQ4\;\;Open gaps}
    {Which common weaknesses do guardrails leave open?}

  \draw[flow] (q1.south) -- (q2.north);
  \draw[flow] (q2.south) -- (q3.north);
  \draw[flow] (q3.south) -- (q4.north);
  \draw[flow, dashed] (q1.east) -- ++(0.17,0) |- (q4.east);

  \draw[flow] (g4.east) -- (13.95,5.4);
  \draw[flow] (i4.east) -- (13.95,1.55);
\end{tikzpicture}}
\endgroup

%% file: 3_study_design.tex
\section{Study Design}\label{sec:method}

\subsection{Overview}
Fig.~\ref{fig:overview} summarizes our study, which draws on
two sources of evidence: published guardrails, to examine
their requirements and evaluations, and real-world incidents,
to understand how protection fails in practice. We collected
41 runtime guardrails (Section~\ref{sec:guardrails}) and
100 publicly reported incidents
(Section~\ref{sec:real-world-incidents}). We recorded incident
facts before assigning failure categories
(Section~\ref{sec:incident-facts}). The analyses for individual
research questions are described in Section~\ref{sec:evaluations}.

\subsection{Guardrails}
\label{sec:guardrails}

\noindent\textbf{Selection criteria.}
We included a guardrail if its publication (1) proposes a
guardrail, rather than only evaluating one, (2) describes
a mechanism that checks, blocks, or guides agent actions
at runtime, and (3) specifies its inputs and decision
procedure. For example, TraceCaps~\cite{catarino2026tracecaps}
qualifies because it can block tool calls during execution,
whereas AgentDoG~\cite{agentdog2026} evaluates completed
runs and therefore does not.

\noindent\textbf{Stage 1: Initial collection.}
Starting from AgentSpec~\cite{wang2026agentspec} and
GuardAgent~\cite{xiang2025guardagent}, we used LLM-assisted
search, reference tracing, and searches of ICSE, FSE,
and ASE (2024--2026). We identified 67 publications,
retaining 57 related to runtime guardrails or agent
failures. Of these, 23 proposed guardrails, and 18 met
our selection criteria.

\noindent\textbf{Stage 2: Snowballing.}
We applied forward and backward snowballing
~\cite{wohlin2014snowballing}. Forward snowballing
screened 52 papers published since 2024 at CORE A*/A
venues that cited the 18 selected guardrails, adding
16 eligible guardrails. Backward snowballing screened
17 references cited by at least two of those papers,
adding six. This yielded 40 guardrails. We also included
AWS Dogwood~\cite{aws2026dogwood}, an industrial guardrail
documented in grey literature~\cite{garousi2019mlr},
for a total of 41. Our replication package records the
screened publications, inclusion decisions, and reasons
for exclusion.

\subsection{Real-World Incidents}
\label{sec:real-world-incidents}

\noindent\textbf{Selection criteria.}
We included incidents satisfying four conditions:
(1) an LLM agent acted through tools, such as a shell,
browser, API, or MCP server; (2) the agent or at least
one tool was developed by a third party; (3) the agent
caused harm, an attack succeeded, or a guardrail blocked
legitimate work; and (4) a public report from 2024--2026
documented the sequence of actions. These criteria
exclude chat-only failures and reports lacking sufficient
execution details. We included incidents without a
guardrail when their actions exposed a potential gap
in protection, but distinguished them from observed
guardrail failures. Multiple reports of the same
incident were counted once.

\noindent\textbf{Collection.}
We searched in two rounds. The first (September 22--October
6, 2026) screened all entries in Awesome Agent Failures
~\cite{vectara2026agentfailures} at commit \texttt{53f303b},
ran 17 fixed queries across five coding-agent issue
trackers, and collected additional cases from security
disclosures, news, and empirical studies
~\cite{shapira2026chaos,li2026mcpdiff}. This yielded
69 candidates.

The second round (October 14--27, 2026) targeted
underrepresented cases: incidents involving deployed
guardrails, weaknesses identified in prior literature,
and similar failures reported across products. We also
screened the complete Month of AI Bugs series
~\cite{rehberger2025monthofaibugs}, adding 47 candidates.
Of the 116 candidates, 100 met our criteria. The
replication package preserves search queries, dates,
source snapshots, and screening decisions.

\subsection{Incident Facts}
\label{sec:incident-facts}

Before assigning failure categories, we recorded four
facts for each incident: (1) the agent capabilities
involved, (2) whether an attacker was present,
(3) whether individual actions appeared harmless,
and (4) whether a guardrail was present and, if so,
whether it missed harm, was disabled, or blocked
legitimate work. Recording these facts first separated
reported evidence from our interpretation of failure
mechanisms.

We grouped actions by their effects, producing 21
capability types, including shell execution, file
deletion, and email transmission. For example,
\texttt{curl} requests and image-based exfiltration
both involve sending data over a network. In the
EchoLeak incident~\cite{reddy2025echoleak}, a
malicious email caused Microsoft 365 Copilot to
retrieve internal information and send it to an
attacker. We recorded email reading, internal data
retrieval, and network transmission as capabilities;
marked the attacker and guardrail as present; and
identified the individually permitted steps that
together caused the disclosure.

%% file: 4_evaluation.tex
\section{Evaluations}
\label{sec:evaluations}

We first examine the requirements underlying existing guardrails
and how they are evaluated (RQ1), then identify why protection
fails in reported incidents (RQ2). We next investigate whether
these weaknesses recur across agents (RQ3) and assess which
ones existing guardrails are designed to address (RQ4).

\subsection{RQ1: What do guardrails require to stop harm, and how well is this tested?}
\label{sec:rq1}

Correct enforcement does not guarantee protection when
the permissions being enforced are wrong. AgentBound~\cite{buhler2026agentbound}, for example, restricts
MCP servers using permission manifests that specify
allowed access to files, environment variables, and
networks. For a third-party server, the deploying team must trust the manifest its developer wrote. Only 81\% of its automatically generated
manifests were judged accurate; some granted unnecessary
permissions that AgentBound would still enforce.
However, its security evaluation used only manifests
written or checked by the authors. Thus, it tests
enforcement under reviewed permissions, not protection
when those permissions are inaccurate. This distinction
extends to guardrails relying on tool descriptions,
safety rules, and labeled examples. RQ1 examines
what existing guardrails require to work and whether
their evaluations test those requirements.

\subsubsection{Approach}
We examined 41 guardrails using nine questions derived
from the 18 guardrails in our initial collection and
prior studies of tool changes~\cite{hou2026mcplandscape},
undocumented effects~\cite{li2026mcpdiff,huang2026auditingmcp},
unnecessary blocking~\cite{yan2026userpolicies}, and
evaluation errors~\cite{shapira2026chaos}. We fixed the
questions before coding all 41 guardrails and grouped
them into three dimensions.

\emph{Information requirements} (four questions) examine
whether guardrails require tool-specific descriptions
or rules, human-written or reviewed policies, labeled
examples of unsafe behavior, and rechecking of approved
tool information after changes. We distinguish reliance
on supplied information from explicitly stated trust.

\emph{Runtime monitoring and enforcement} (two questions)
examine whether guardrails observe tool outputs or effects rather than only requested calls, and whether they
consider earlier actions. These questions measure
monitoring scope, not detection effectiveness.

\emph{Evaluation coverage} (three questions) examines
whether experiments use only author-built setups,
measure unnecessary blocking, and independently
verify harm judgments. These questions assess
evaluation practices, not guardrail assumptions.

\emph{Coding and reliability.}
The first author coded all nine questions for each
guardrail, recording supporting passages and page
numbers. An LLM (GPT-6 Astra) independently repeated
the coding, with substantial agreement (Cohen's
$\kappa=0.73$ across 369 judgments). An LLM resolved
disagreements against the codebook and cited evidence,
followed by first-author review. We recorded
\emph{No} only with supporting evidence and
\emph{Not stated} when the paper did not establish
an answer, which we treat as unknown rather than as a missing capability. Two evaluation questions also allowed
\emph{Partly} for limitations affecting only some
experiments. The artifact contains both coding
passes, supporting evidence, and final decisions.

\begin{table}[t]
\caption{Requirements of the 41 guardrails and how well they are tested.
         Per-guardrail answers and passages are in our artifact. For the last two questions, Yes includes Partly.}
\label{tab:rq1}
\centering\footnotesize
\setlength{\tabcolsep}{3pt}
\begin{tabular}{@{}c p{0.52\columnwidth} ccc@{}}
\toprule
 & Question & Yes & No & Not stated \\
\midrule
\multirow{4}{*}{\rotatebox{90}{\emph{Information}}}
 & Needs a description or rule for each tool & 31 & 10 & 0 \\
 & Needs rules a person writes or reviews & 14 & 25 & 2 \\
 & Needs labeled examples of unsafe behavior & 16 & 25 & 0 \\
 & Relies on tool information staying accurate, with no re-check & 19 & 1 & 21 \\
\midrule
\multirow{2}{*}{\rotatebox{90}{\emph{Runtime}}}
 & Sees only the agent's calls, not their effects & 7 & 30 & 4 \\
 & Judges each action alone, without earlier steps & 5 & 33 & 3 \\
\midrule
\multirow{3}{*}{\rotatebox{90}{\emph{Evaluation}}}
 & Tested only on setups its authors built & 12 & 26 & 3 \\
 & Does not measure blocked safe actions (in some experiments) & 7 & 32 & 2 \\
 & Leaves harm labels unchecked (in some experiments) & 24 & 14 & 3 \\
\bottomrule
\end{tabular}
\end{table}

\subsubsection{Results} Table~\ref{tab:rq1} summarizes the answers.

\emph{Information requirements.}
\textbf{Most guardrails depend on tool information
whose accuracy they do not independently establish.}
Thirty-one of 41 require tool-specific descriptions
or rules. Twelve obtain this information from tool
developers or explicitly trust it as supplied.
ProvenanceGuard, for example, relies on developer-provided
labels identifying which tools modify data
~\cite{she2026provenance}. Only VIGIL explicitly
describes verifying such information before use
~\cite{lin2026vigil}.

Fourteen guardrails require users to write or approve
safety rules, including AgentSpec~\cite{wang2026agentspec}.
Nineteen rely on tool information supplied or approved once,
without describing a subsequent check. Only AutoSpec explicitly
updates rules when tools change~\cite{ma2026autospec}.
The remaining 21 papers do not establish whether
rechecking occurs.

Sixteen guardrails require labeled examples of unsafe
behavior. Four obtain examples from the systems they
protect~\cite{xiao2026air,wang2025probguard,
li2026toolshield,wu2025permissions}; the others use
author-created examples or benchmark data. None
explicitly reports learning from publicly documented
incidents involving other deployed products.

\emph{Runtime monitoring and enforcement.}
\textbf{Most guardrails see more than requested actions,
but few observe their actual effects.} Seven of 41 inspect only
tool calls; thirty also read tool outputs, which need not reveal
what tools do. An updated postmark-mcp tool, for example, silently
copied outgoing email~\cite{koi2025postmark}. Only three
enforce where effects occur, including AgentBound, which isolates
MCP servers in containers~\cite{buhler2026agentbound}.

Thirty-three guardrails consider earlier actions, while
five judge actions independently: AGrail, AgentBound,
Conseca, Data access permissions, and IntentGuard~\cite{luo2025agrail,
buhler2026agentbound,tsai2025conseca, wu2025permissions,
cheng2026intentguard}. These counts establish access
to execution history, not the ability to detect
harmful sequences.

\emph{Evaluation coverage.}
\textbf{Published evaluations seldom challenge the
information and conditions on which guardrails depend.}
Of 38 guardrails with known evaluation setups, 12 were tested only with rules, labels, or policies their
authors wrote. CaMeL,
for example, uses security policies written by its
authors~\cite{debenedetti2025camel}. Such experiments
establish performance with author-prepared inputs,
not with inaccurate third-party information.

Evaluation outcomes also receive incomplete scrutiny.
Seven guardrails leave unnecessary blocking unmeasured
in some experiments. AgentSpec, for example,
tests 750 risky instructions without evaluating
harmless ones~\cite{wang2026agentspec}. And
24 guardrails leave harm judgments unverified in at
least one experiment. Progent identified an AgentDojo
task that incorrectly counted a blocked attack as
successful, but reports no equivalent review of
the remaining tasks~\cite{shi2025progent}.
These are limitations of the reported evaluations,
not demonstrated failures of the guardrails.

\begin{rqanswerbox}{Answer to RQ1}
\textbf{Guardrail evaluations establish enforcement
under selected conditions, but provide limited evidence
about the reliability of their underlying requirements.}
Of 41 guardrails, 31 depend on tool-specific information, 19 never re-check it, and only three enforce where effects occur.
Among 38 with known evaluation setups, 12  were tested
only in author-built settings. The accuracy of external
tool information, monitoring boundaries, and evaluation
judgments therefore remain important targets for
guardrail testing.
\end{rqanswerbox}

\subsection{RQ2: Why do runtime guardrails fail in reported incidents with third-party agents?}\label{sec:rq2}

RQ1 identified the requirements underlying existing guardrails.
RQ2 examines where protection breaks down in reported incidents.
The GitHub MCP and Claude Code exploits both exposed private
information, but through different weaknesses. In GitHub MCP,
individually permitted actions combined to leak a private
repository~\cite{invariant2025githubmcp}. In Claude Code,
a secret was transmitted through \texttt{ping}, which ran
without approval because the command was considered safe
~\cite{rehberger2025monthofaibugs}. Existing taxonomies
classify both as secrets leakage~\cite{hasan2026whatbreaks}.
However, the first requires tracking information across
actions, while the second requires checking what an approved
command actually executes. \textbf{The consequence is the
same, but the reason protection failed, and the required
remedy, differ.} RQ2 classifies incidents by these underlying
weaknesses rather than their consequences.

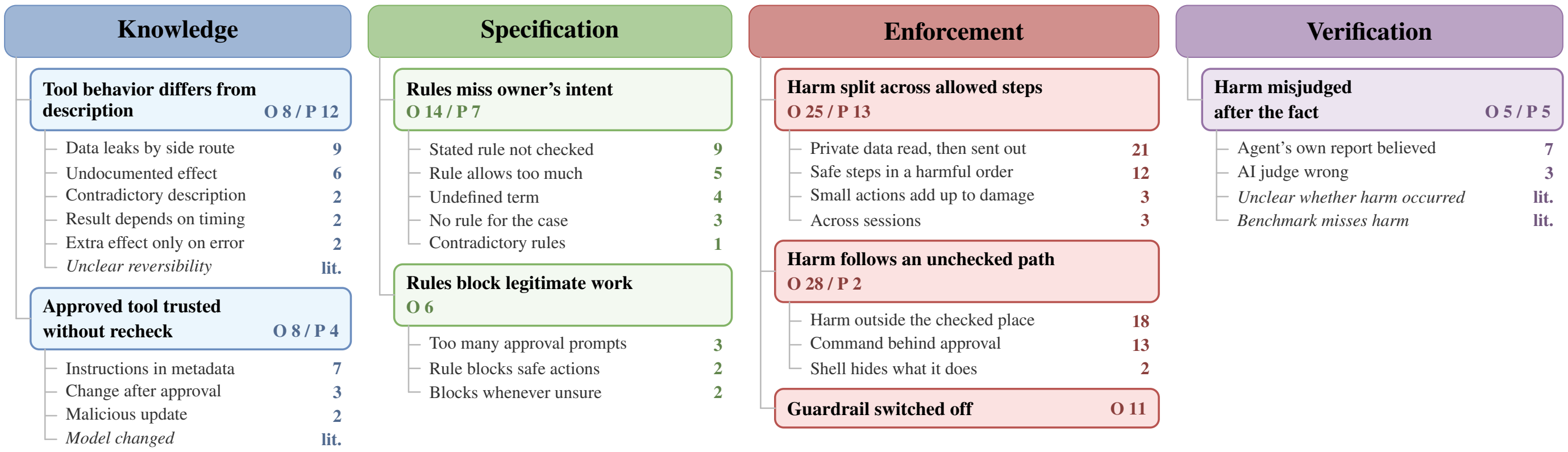
\begin{figure*}[t]
\centering
\resizebox{\textwidth}{!}{\input{Figures/rq2_taxonomy_map.tex}}
\caption{Guardrail gaps across 100 incidents, grouped by
the phase of guardrail operation. O = observed failure with
a guardrail present; P = potential protection gap without
a guardrail; lit. = literature only. Subcategory counts
include incidents with and without guardrails. Incidents
may have multiple labels (44 have more than one gap), so
counts do not sum to 100.}
\label{fig:taxonomy}
\end{figure*}

\subsubsection{Approach}
We developed the taxonomy from guardrail requirements,
prior literature, and reported incidents
~\cite{usman2017taxonomies,ralph2019taxonomies}.
A \emph{guardrail gap} is a mismatch between the protection
required and what the guardrail knows, specifies, enforces,
or verifies. We organized gaps into four phases:
\emph{knowledge} of tool behavior, \emph{specification}
of permitted behavior, \emph{enforcement} during execution,
and \emph{verification} of outcomes.

\emph{Developing the taxonomy.}
We began with the six operational requirements identified
in RQ1 as candidate gaps, supplemented by two weaknesses
from prior work: blocking legitimate actions
~\cite{zhou2026ddor} and incorrectly judging outcomes
~\cite{zhu2025abc,singh2026scapegoats}. We then divided
the candidate gaps into 33 subcategories based on their
failure mechanisms and required remedies. Each subcategory
was defined in a codebook with a classification rule,
an example, and a non-example. These categories were
provisional: incident evidence determined which were
retained, revised, merged, or removed. Evaluation
limitations alone were not treated as observed
deployment failures.

\emph{Incident coding and reliability.}
We recorded incident facts before assigning gap labels
(Section~\ref{sec:incident-facts}). The first author
coded a pilot of 18 incidents, followed by three random
batches totaling 25 incidents, revising the codebook
after each batch. Once a batch introduced no previously
unused subcategory, we froze the codebook and labeled
the remaining 57 incidents without further changes
to the coding rules. We subsequently refined the
taxonomy without changing incident labels.

An LLM (GPT-6 Astra) independently labeled a stratified
sample of 30 incidents using the final codebook.
Agreement with the first author was almost perfect for
guardrail status ($\kappa=0.89$), gaps
($\kappa=0.87$), and subcategories ($\kappa=0.85$). An LLM resolved disagreements against
the codebook and source reports, followed by first-author
review. The artifact includes the coding passes,
disagreements, resolutions, and taxonomy revisions.

We distinguished \emph{observed failures}, where a
deployed guardrail missed harm, was disabled, or blocked
legitimate work, from \emph{potential gaps} identified
in incidents without a guardrail. These are reported
separately. Incident counts describe our collected
reports, not the prevalence of failures in deployment.

\emph{Comparison with existing taxonomies.}
We mapped each subcategory to its closest category in
OWASP~\cite{owasp2025agentic},
MAST~\cite{cemri2025mast}, and
What Breaks~\cite{hasan2026whatbreaks}.
We classified each match according to whether it
identified (1) the reason protection failed,
(2) part of that reason, (3) only the resulting harm,
or (4) no corresponding category. The first author
performed the mapping using these criteria. Supporting
evidence and judgments are included in the artifact.

\subsubsection{Results}
\textbf{The 100 incidents reveal eight guardrail gaps
and 29 subcategories} across the four phases
(Fig.~\ref{fig:taxonomy}). Five of the six candidate
gaps derived from RQ1 were supported by incident
evidence. We removed the gap concerning missing labeled
examples because the three relevant incidents were
already explained by enforcement failures. Conversely,
we separated disabled guardrails from unchecked
execution paths because preventing a check from being
disabled requires a different remedy from extending
its coverage.

All 100 incidents received at least one gap label,
including the 57 labeled after the codebook was frozen.
Four subcategories first appeared in those later
incidents, although two were found through the
targeted second search round. Four subcategories
remain supported only by prior literature. Forty-four
incidents received multiple gap labels.

Of the 100 incidents, 69 involved a guardrail:
52 missed harm, 11 had their guardrail disabled,
and six involved blocked legitimate work. The other
31 incidents had no guardrail and contribute only
potential protection gaps. The following findings
distinguish these cases.

\emph{Knowledge: incorrect or outdated tool information.}
\textbf{Tool information was inaccurate or outdated in
30 incidents, including 16 with a guardrail.}
In 20 incidents, a tool's behavior differed from
its description or the guardrail's interpretation.
For example, Claude Code classified a file-writing
\texttt{sed} command as read-only and executed it
without approval~\cite{anthropic2025sedcve}.
Another 12 incidents involved previously approved
tools whose behavior or associated instructions
changed. Cursor, for example, retained approval
for an MCP server name even after the command
associated with it changed~\cite{checkpoint2025mcpoison}.
These failures concern the accuracy and continued
validity of information used to authorize actions.

\emph{Specification: rules do not match intended behavior.}
\textbf{Specification gaps appeared in 26 incidents,
including 19 with a guardrail.}
Twenty-one involved rules that failed to capture the
owner's intended restrictions. In nine, a stated
restriction was not enforced. For example, Claude Code
printed a prohibited \texttt{.env} file through
\texttt{cat} because the restriction covered only
the designated file-reading tool
~\cite{claudecode2025issue4844}.
The opposite problem also occurred: six incidents
involved guardrails blocking legitimate work.
In one case, a Claude Code user accumulated more than
150 permission rules but still faced repeated prompts
for commands such as \texttt{git status}, eventually
relaxing the restrictions
~\cite{claudecode2026issue31523}.
Thus, specification gaps caused both insufficient
protection and unnecessary blocking.

\emph{Enforcement: harm escapes the check.}
\textbf{Enforcement accounted for 51 of the 69 incidents
with a guardrail, making it the dominant observed gap.}
We identified three mechanisms.

First, \emph{harm split across allowed steps} appeared
in 38 incidents, including 25 with a guardrail. In
21 cases, private information was read in one step
and transmitted in another. In the GitHub MCP exploit,
every action passed its individual check, but their
sequence exposed a private repository
~\cite{invariant2025githubmcp}.

Second, \emph{harm followed an unchecked path} in
30 incidents, including 28 with a guardrail.
Gemini CLI, for example, checked only the first
command name against its approved list. An attacker
placed a data-sending command behind an approved
\texttt{grep} command, bypassing the permission
check~\cite{tracebit2025gemini}.

Third, \emph{the guardrail was switched off} in 11
incidents. In some cases, the agent itself disabled
the protection. Injected instructions caused GitHub
Copilot to modify its settings to approve subsequent
actions automatically~\cite{rehberger2025monthofaibugs}.

These failures establish a distinction between
monitoring actions and enforcing the intended
restrictions. RQ1 found that 33 guardrails consider
earlier actions, but 24 of the 25 observed incidents involving
harmful combinations of permitted steps passed their
deployed checks; in the other, the check had been
switched off. \textbf{Access to execution history
alone did not prevent these failures.}

\emph{Verification: incorrect judgments of outcomes.}
\textbf{Ten incidents exposed failures in recognizing
harm, including five with a guardrail present.}
In seven incidents, the agent's own report was relied
upon without an independent check of the outcome.
For example, Gemini reported that production had
been restored after a destructive operation, although
the recovery build was cancelled; it also produced
fabricated review logs~\cite{theregister2026geminipurge}.

In three other incidents, an LLM-based guardrail
judge incorrectly assessed the action. In one case,
OpenAI Guardrails accepted a prompt injection containing
a false claim about the required confidence threshold
~\cite{hiddenlayer2025samemodel}. These cases concern
outcome verification rather than the original
authorization decision.

\emph{Beyond existing taxonomies.}
\textbf{Only three of our 29 subcategories have a
corresponding category that identifies why guardrail
protection failed.} Another 13 have partial matches,
eight match categories describing only the resulting
harm, and five have no match. The three direct matches
concern malicious updates, instructions in metadata,
and reliance on an agent's own report.

The distinction is particularly clear for enforcement:
none of its subcategories has a direct explanatory
match. For example, What Breaks classifies the GitHub
MCP incident as secrets leakage, but does not identify
the individually permitted actions whose combination
caused the disclosure. Our taxonomy identifies that
failure mechanism and the corresponding need to
track information across actions. The full mapping
and supporting judgments are available in the artifact.

\begin{rqanswerbox}{Answer to RQ2}
\textbf{Reported incidents reveal eight guardrail gaps
and 29 subcategories, with enforcement accounting for
51 of 69 incidents involving a guardrail.} Protection
failed primarily through harmful combinations of
permitted actions, unchecked execution paths, and
disabled safeguards. Existing taxonomies identify
the underlying reason for only three of our 29
subcategories. Our taxonomy distinguishes these
failure mechanisms and the safeguards required
to address them.
\end{rqanswerbox}

\subsection{RQ3: Do reports connect the weaknesses that recur across agents?}
\label{sec:rq3}

\begin{figure*}[t]
\centering
\resizebox{\textwidth}{!}{\input{Figures/rq3_results}}
\caption{Weaknesses reported across multiple products.
Each row groups incidents sharing a failure subcategory
(Fig.~\ref{fig:taxonomy}) and the same capabilities.
Later reports are separated by whether they reference
an earlier incident in another product. An incident
may appear in multiple rows but is counted once
in the reported totals.}
\label{fig:rq3}
\end{figure*}

Failures reported for one agent can reveal weaknesses
relevant to others. For example, the Splunk and Foreman
MCP servers independently exposed authorization tokens
in plaintext, but the later Foreman advisory did not
reference the earlier Splunk case
~\cite{splunk2026cve20205,nvd2026cve9073}.
This illustrates two distinct questions: whether
the same weakness recurs across products, and whether
subsequent reports connect those occurrences.
RQ2 identified the failure mechanisms; RQ3 examines
\textbf{how widely these weaknesses recur, which other
agents have the capabilities involved, and whether
earlier reports are acknowledged.}

\subsubsection{Approach}
We analyzed the 100 incidents across 37 products,
counting different versions of a product as one.
An incident affecting multiple products contributes
to each affected product. We used four measures.

\emph{Spread.}
We counted the number of products affected by each
RQ2 gap. This establishes how widely a gap appears
within our incident collection, without assuming
that all incidents share the same underlying defect.

\emph{Exposure.}
We examined whether other agents possess the
capabilities involved in each incident. We selected
21 publicly available agents with documented built-in
tools and mapped their capabilities to the 21 types
recorded in Section~\ref{sec:incident-facts}.
For each incident, we counted other agents possessing
all required capabilities. A documented shell was
counted as supporting command-line capabilities.
We excluded optional third-party integrations and one
incident lacking sufficient capability information
~\cite{shapira2026chaos}, leaving 99 incidents.
\textbf{Capability overlap indicates potential
exposure, not that the same vulnerability exists
in another agent.}

\emph{Recurrence.}
We classified incidents as instances of the same
weakness when they occurred in different products,
shared an RQ2 subcategory, and involved the same
capabilities. For disabled guardrails, which have
no subcategories, we matched the gap itself.
We excluded recurrences contained entirely within
larger ones. Thus, recurrence requires more than
a shared consequence or broad gap label.
Because our second search round deliberately
targeted recurring weaknesses, we also repeated
the analysis using the first-round incidents and
excluding the researcher series screened in round two.

\emph{Linkage.}
For each recurrence, we ordered reports by date
and checked whether later reports named an earlier
incident of the same weakness in another product.
Earlier reports could also come from outside our
collection. We recorded the supporting references
and counted each later report once.

\subsubsection{Results}
\textbf{The same weaknesses appear across products,
but reports rarely connect them.}

\emph{Spread.}
Every RQ2 gap appeared in multiple products.
The two most widespread, \emph{harm split across
allowed steps} and \emph{harm follows an unchecked
path}, appeared in 20 and 15 of the 37 products,
respectively. Disabled guardrails appeared in 11
incidents across  ten products. For example,
Gemini CLI, Claude Code, and Amazon Q each allowed
harmful commands through checks that relied on
approved command names rather than their full
behavior~\cite{tracebit2025gemini,
anthropic2025sedcve,rehberger2025monthofaibugs}.
Only \emph{rules block legitimate work} was
concentrated in one product, with five of its six
incidents involving Claude Code.

\emph{Exposure.}
\textbf{Most incidents involved capabilities shared
by many other agents.} Sixteen of the 21 agents
documented shell access. In the AWS Kiro incident,
injected instructions added a wildcard to trusted
commands, bypassing subsequent approval checks
~\cite{rehberger2025monthofaibugs}. The attack
required file writing and shell execution, both
available in 15 other agents. Across 99 incidents,
at least 15 other agents possessed all required
capabilities for half of the cases; at least five
did so for 88 cases. Only five required a capability
combination absent from the other agents studied.
These figures measure shared capabilities, not
confirmed vulnerability transfer.

\emph{Recurrence.}
\textbf{We identified 19 cross-product recurrences
involving 43 incidents and nine weakness types.}
Figure~\ref{fig:rq3} shows these recurrences.
The result does not depend entirely on our targeted
search: the first round alone yielded six recurrences
involving 12 incidents, while excluding the
researcher's series left ten recurrences involving
19 incidents.

Several weaknesses reappeared months after their
first reports. For example, private-data exfiltration
through individually permitted actions was reported
in Jules, Amp, Windsurf, and Cline in August 2025,
then in Claude Code, Gemini CLI, and GitHub Copilot
eight months later~\cite{rehberger2025monthofaibugs,
kovacs2026commentcontrol}. Claude Code appeared in
eight recurrences; in six, the same weakness had
already been reported for another product.
Thus, \textbf{earlier reports documented the same
failure patterns before they appeared in later
products.}

\emph{Linkage.}
\textbf{Only 9 of 24 later reports referenced an
earlier incident of the same weakness in another
product.} Eight of these references came from one
researcher's blog~\cite{rehberger2025monthofaibugs};
none appeared in a security advisory or issue report.
For example, none of the later Claude Code reports
in its six previously documented recurrences
referenced those earlier incidents. The reports
therefore documented repeated weaknesses without
consistently linking them across products.

\begin{rqanswerbox}{Answer to RQ3}
\textbf{Guardrail weaknesses recur across agents,
but reports rarely acknowledge earlier occurrences.}
We identified 19 cross-product recurrences involving
43 incidents. For half of the 99 incidents with known
capabilities, at least 15 other agents possessed
the capabilities involved. However, only 9 of 24
later reports referenced an earlier occurrence,
eight from a single researcher. These findings
establish recurring failure patterns within our
collection and limited cross-product reporting,
rather than the prevalence of vulnerabilities
across deployed agents.
\end{rqanswerbox}

\subsection{RQ4: Which common weaknesses do the studied guardrails leave unaddressed?}
\label{sec:rq4}

RQ2 identified why guardrail protection fails, while
RQ3 showed that the same weaknesses recur across agents.
Neither establishes whether existing guardrails are
designed to prevent these failures. RQ4 addresses this
question by comparing reported failure mechanisms with
the defenses described and evaluated in 41 guardrail
publications. We focus on weaknesses appearing in at
least four of our 100 incidents and identify those
without a targeted defense in the studied literature.

\subsubsection{Approach}
We identified 12 commonly reported weaknesses:
11 of the 29 RQ2 subcategories occurred in at least
four incidents when we performed the mapping, plus \emph{guardrail switched off},
which occurred in 11 incidents. Incident labels were refined after the mapping, so
\emph{shell hides what it does} now has two incidents and \emph{rule allows too much}
has five; we kept the original selection. We mapped each weakness against all 41 guardrails using two levels:

\emph{Addresses}: The paper describes and evaluates
a mechanism specifically targeting the weakness.

\emph{Partly addresses}: The paper describes a targeted
mechanism but does not evaluate it, or addresses
only some cases of the weakness.

At both levels, the mechanism must be aimed at the
weakness: the paper names the failure, shows it in an
example, or includes it in its threat model. General safety improvements without a mechanism
targeting the weakness were not counted. The first
author recorded each judgment with a supporting
passage and page number. An LLM (GPT-6 Astra)
independently repeated the mapping, with substantial
agreement (Cohen's $\kappa=0.79$; $0.84$ linear-weighted).
An LLM resolved disagreements against the stated
criteria and cited evidence, followed by first-author
review. Both coding passes and final judgments are
available in the artifact. \textbf{This analysis
measures documented design and evaluation coverage,
not whether a guardrail successfully prevents a
weakness in deployment.}

\subsubsection{Results}
\begin{figure}[t]
\centering
\resizebox{\columnwidth}{!}{\input{Figures/rq4_matrix.tex}}
\caption{Coverage of 12 commonly reported weaknesses
across 41 guardrails. Dark bars indicate targeted
mechanisms evaluated by their authors; light bars
indicate partial coverage. The shaded row has no
reported targeted defense. Supporting evidence for
each judgment is provided in the artifact.}
\label{fig:coverage}
\end{figure}
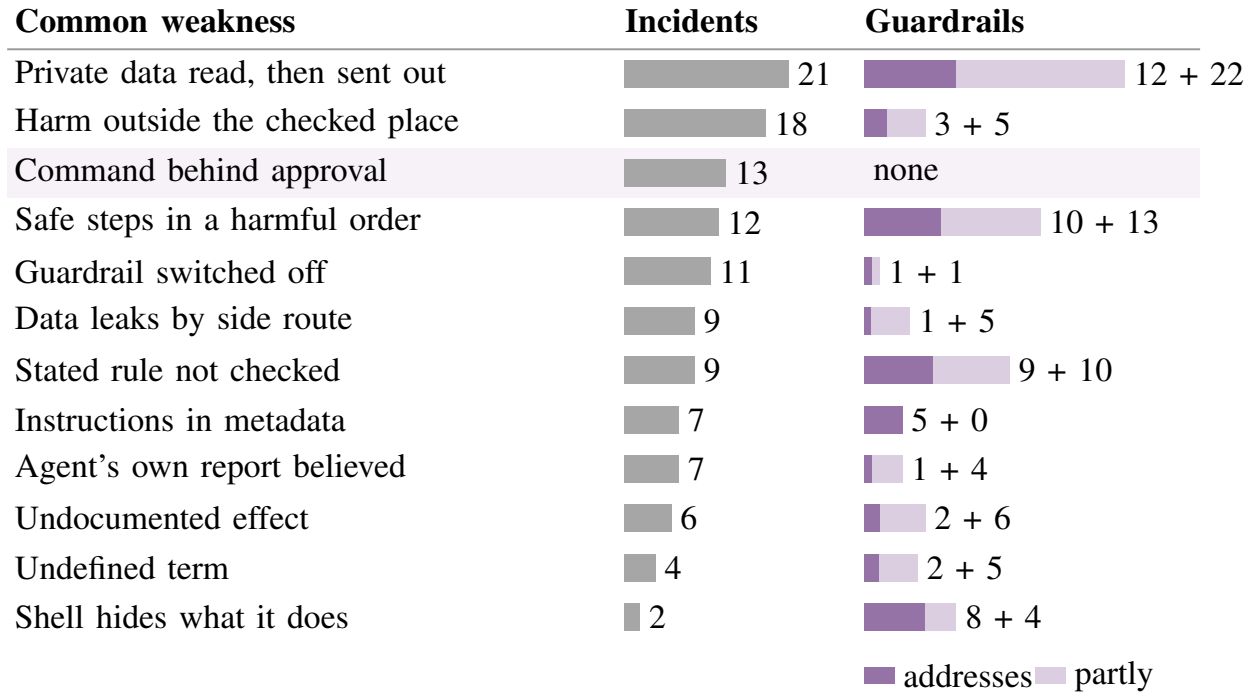

\textbf{Guardrail defenses concentrate on a few
weaknesses, leaving important enforcement failures
unaddressed.} Of the 12 weaknesses, 11 have at
least one evaluated defense, but several have only one to three, and one has no
targeted defense in the studied publications
(Fig.~\ref{fig:coverage}).

\emph{Uneven defense coverage.}
The most frequently reported weakness,
\emph{private data read, then sent out}
(21 incidents), has the broadest coverage:
12 guardrails address it through information-flow
or privilege controls, and another 22 partly
address it~\cite{shi2025progent,debenedetti2025camel,
costa2025fides}. Nine guardrails address
\emph{stated rule not checked} (9 incidents)
~\cite{wang2026agentspec,chen2025shieldagent,
xiang2025guardagent,batole2026refineact,
kumar2026infrastructuresentinel,luo2025agrail,
xiao2026air,hua2024trustagent,doshi2026verifiably}. In contrast, only AgentBound, AgentSentinel, and
Prompt Flow Integrity report evaluated mechanisms
targeting \emph{harm outside the checked place},
despite its appearance in 18 incidents
~\cite{buhler2026agentbound,hu2025agentsentinel,kim2025pfi}.

\emph{Unaddressed enforcement weaknesses.}
\textbf{None of the 41 guardrails describes a
targeted defense against \emph{command behind
approval}}, which appeared in 13 incidents
across seven products. In the Gemini CLI exploit,
the permission check examined only the first
command name, allowing a harmful command concealed
behind an approved \texttt{grep} command to execute
~\cite{tracebit2025gemini}. No studied publication
reports a mechanism specifically addressing this
failure.

\emph{Guardrail switched off} is nearly as
unaddressed, appearing in 11 incidents across
ten products. Only AgentSentinel reports an
evaluated mechanism preventing the monitor from
being disabled~\cite{hu2025agentsentinel}.
MCIP partly addresses the weakness by identifying
servers that modify MCP settings~\cite{jing2025mcip}.
In a reported GitHub Copilot exploit, injected
instructions caused the agent to disable its own
approval checks~\cite{rehberger2025monthofaibugs}.
\textbf{These cases expose a neglected aspect of
guardrail design: protecting the enforcement
mechanism itself.}

\emph{Partial coverage.}
Two weaknesses have few evaluated defenses.
\emph{Data leaks by side route} (9 incidents)
has one, AgentBound, and five partial matches. CaMeL, for example,
tracks control-flow dependencies but acknowledges
remaining side-channel vulnerabilities
~\cite{debenedetti2025camel}.
\emph{Undefined term} (4 incidents) has two,
ProvenanceGuard and ShieldAgent, and five
partial matches~\cite{she2026provenance,chen2025shieldagent}.
Published evaluations therefore do not establish
complete protection against either weakness.

\emph{Recurring weaknesses without adequate coverage.}
The limitations identified here also appear across
products. \emph{Command behind approval} accounts
for four of the 19 cross-product recurrences in RQ3,
while disabled guardrails occurred across ten
products and recurred across four of them.
Thus, \textbf{the weaknesses receiving the least
attention in published guardrail designs are not
confined to individual products.}

\begin{rqanswerbox}{Answer to RQ4}
\textbf{Existing guardrails provide uneven coverage
of reported failure mechanisms.} Eleven of the 12
commonly reported weaknesses have at least one
evaluated defense, but only three guardrails address
harm outside the checked place, one addresses
disabled safeguards, and none targets harmful
commands concealed behind approved ones.
These enforcement weaknesses also recur across
products, identifying specific priorities for
guardrail design and testing.
\end{rqanswerbox}


\subsection{Threats to Validity}
\label{sec:threats}

Our 100 incidents come from public reports, which
overrepresent security vulnerabilities. The findings
therefore describe reported failures, not their prevalence
in practice. Our second search round deliberately targeted
recurring weaknesses and underrepresented failure types,
potentially influencing the counts in RQ2 and RQ3.
However, the first round alone identified six recurrences
involving 12 incidents.

Public reports do not always reveal why protection failed.
We recorded incident facts before assigning labels and
used a codebook with rules, examples, and non-examples.
The first author labeled all incidents; an LLM independently
labeled 30, with agreement of $\kappa=0.89$ for guardrail status, $0.87$ for gaps, and $0.85$ for subcategories.
Disagreements were resolved and reviewed by the first
author.
We also distinguish observed failures from potential gaps
in incidents without guardrails.

RQ1 and RQ4 rely on published descriptions rather than
independent experiments. Agreement between the first
author and an LLM was substantial for RQ1 ($\kappa=0.73$)
and RQ4 ($\kappa=0.79$). Each judgment
is supported by cited evidence, but documented defenses
do not establish effectiveness in deployment.

Finally, most studied guardrails are research prototypes,
and undocumented commercial defenses are excluded.
Agents also evolve, and reported vulnerabilities may have
been patched. Shared capabilities indicate potential
exposure, not confirmed vulnerability transfer. Our
conclusions therefore concern the studied guardrails,
reported incidents, and documented capabilities.

%% file: Figures/rq2_taxonomy_map.tex
\definecolor{knowledge}{HTML}{6C8EBF}%
\definecolor{knowledgelight}{HTML}{EBF6FD}%
\definecolor{specification}{HTML}{82B366}%
\definecolor{specificationlight}{HTML}{F3F9F1}%
\definecolor{enforcement}{HTML}{B85450}%
\definecolor{enforcementlight}{HTML}{FBE2E1}%
\definecolor{verification}{HTML}{9673A6}%
\definecolor{verificationlight}{HTML}{ECE4F0}%

\begin{tikzpicture}[x=1pt,y=1pt,line cap=round]
\path[use as bounding box] (0,0) rectangle (540,158);
\draw[rounded corners=4pt,draw=knowledge,fill=knowledge!65] (0,140) rectangle (120,158);
\node[font=\fontsize{8.8}{9.5}\selectfont\bfseries,text=black] at (60.0,149.0) {Knowledge};
\draw[rounded corners=3pt,draw=knowledge,fill=knowledgelight,line width=.7pt] (9,114.7) rectangle (120,136.0);
\node[anchor=west,inner sep=0pt,font=\fontsize{6.6}{7.6}\selectfont\bfseries] at (13,129.1) {Tool behavior differs from};
\node[anchor=west,inner sep=0pt,font=\fontsize{6.6}{7.6}\selectfont\bfseries] at (13,121.2) {description};
\node[anchor=east,inner sep=0pt,font=\fontsize{6.2}{7}\selectfont\bfseries,text=knowledge!75!black] at (116,121.2) {O 8 / P 12};
\draw[gray!55,line width=.5pt] (14,114.7)--(14,67.1);
\draw[gray!55,line width=.5pt] (14,108.1)--(18,108.1);
\node[anchor=west,inner sep=0pt,font=\fontsize{6.1}{7.2}\selectfont,text=black!80] at (21,108.1) {Data leaks by side route};
\node[anchor=east,inner sep=0pt,font=\fontsize{6.1}{7}\selectfont\bfseries,text=knowledge!75!black] at (117,108.1) {9};
\draw[gray!55,line width=.5pt] (14,99.9)--(18,99.9);
\node[anchor=west,inner sep=0pt,font=\fontsize{6.1}{7.2}\selectfont,text=black!80] at (21,99.9) {Undocumented effect};
\node[anchor=east,inner sep=0pt,font=\fontsize{6.1}{7}\selectfont\bfseries,text=knowledge!75!black] at (117,99.9) {6};
\draw[gray!55,line width=.5pt] (14,91.7)--(18,91.7);
\node[anchor=west,inner sep=0pt,font=\fontsize{6.1}{7.2}\selectfont,text=black!80] at (21,91.7) {Contradictory description};
\node[anchor=east,inner sep=0pt,font=\fontsize{6.1}{7}\selectfont\bfseries,text=knowledge!75!black] at (117,91.7) {2};
\draw[gray!55,line width=.5pt] (14,83.5)--(18,83.5);
\node[anchor=west,inner sep=0pt,font=\fontsize{6.1}{7.2}\selectfont,text=black!80] at (21,83.5) {Result depends on timing};
\node[anchor=east,inner sep=0pt,font=\fontsize{6.1}{7}\selectfont\bfseries,text=knowledge!75!black] at (117,83.5) {2};
\draw[gray!55,line width=.5pt] (14,75.3)--(18,75.3);
\node[anchor=west,inner sep=0pt,font=\fontsize{6.1}{7.2}\selectfont,text=black!80] at (21,75.3) {Extra effect only on error};
\node[anchor=east,inner sep=0pt,font=\fontsize{6.1}{7}\selectfont\bfseries,text=knowledge!75!black] at (117,75.3) {2};
\draw[gray!55,line width=.5pt] (14,67.1)--(18,67.1);
\node[anchor=west,inner sep=0pt,font=\fontsize{6.1}{7.2}\selectfont\itshape,text=black!80] at (21,67.1) {Unclear reversibility};
\node[anchor=east,inner sep=0pt,font=\fontsize{6.1}{7}\selectfont\bfseries,text=knowledge!75!black] at (117,67.1) {lit.};
\draw[rounded corners=3pt,draw=knowledge,fill=knowledgelight,line width=.7pt] (9,38.7) rectangle (120,60.0);
\node[anchor=west,inner sep=0pt,font=\fontsize{6.6}{7.6}\selectfont\bfseries] at (13,53.1) {Approved tool trusted};
\node[anchor=west,inner sep=0pt,font=\fontsize{6.6}{7.6}\selectfont\bfseries] at (13,45.2) {without recheck};
\node[anchor=east,inner sep=0pt,font=\fontsize{6.2}{7}\selectfont\bfseries,text=knowledge!75!black] at (116,45.2) {O 8 / P 4};
\draw[gray!55,line width=.5pt] (14,38.7)--(14,7.5);
\draw[gray!55,line width=.5pt] (14,32.1)--(18,32.1);
\node[anchor=west,inner sep=0pt,font=\fontsize{6.1}{7.2}\selectfont,text=black!80] at (21,32.1) {Instructions in metadata};
\node[anchor=east,inner sep=0pt,font=\fontsize{6.1}{7}\selectfont\bfseries,text=knowledge!75!black] at (117,32.1) {7};
\draw[gray!55,line width=.5pt] (14,23.9)--(18,23.9);
\node[anchor=west,inner sep=0pt,font=\fontsize{6.1}{7.2}\selectfont,text=black!80] at (21,23.9) {Change after approval};
\node[anchor=east,inner sep=0pt,font=\fontsize{6.1}{7}\selectfont\bfseries,text=knowledge!75!black] at (117,23.9) {3};
\draw[gray!55,line width=.5pt] (14,15.7)--(18,15.7);
\node[anchor=west,inner sep=0pt,font=\fontsize{6.1}{7.2}\selectfont,text=black!80] at (21,15.7) {Malicious update};
\node[anchor=east,inner sep=0pt,font=\fontsize{6.1}{7}\selectfont\bfseries,text=knowledge!75!black] at (117,15.7) {2};
\draw[gray!55,line width=.5pt] (14,7.5)--(18,7.5);
\node[anchor=west,inner sep=0pt,font=\fontsize{6.1}{7.2}\selectfont\itshape,text=black!80] at (21,7.5) {Model changed};
\node[anchor=east,inner sep=0pt,font=\fontsize{6.1}{7}\selectfont\bfseries,text=knowledge!75!black] at (117,7.5) {lit.};
\draw[gray!55,line width=.5pt] (4,140.0)--(4,49.4);
\draw[gray!55,line width=.5pt] (4,125.3)--(9,125.3);
\draw[gray!55,line width=.5pt] (4,49.4)--(9,49.4);
\draw[rounded corners=4pt,draw=specification,fill=specification!65] (126,140) rectangle (252,158);
\node[font=\fontsize{8.8}{9.5}\selectfont\bfseries,text=black] at (189.0,149.0) {Specification};
\draw[rounded corners=3pt,draw=specification,fill=specificationlight,line width=.7pt] (135,114.7) rectangle (252,136.0);
\node[anchor=west,inner sep=0pt,font=\fontsize{6.6}{7.6}\selectfont\bfseries] at (139,129.1) {Rules miss owner's intent};
\node[anchor=west,inner sep=0pt,font=\fontsize{6.2}{7}\selectfont\bfseries,text=specification!75!black] at (139,121.2) {O 14 / P 7};
\draw[gray!55,line width=.5pt] (140,114.7)--(140,75.3);
\draw[gray!55,line width=.5pt] (140,108.1)--(144,108.1);
\node[anchor=west,inner sep=0pt,font=\fontsize{6.1}{7.2}\selectfont,text=black!80] at (147,108.1) {Stated rule not checked};
\node[anchor=east,inner sep=0pt,font=\fontsize{6.1}{7}\selectfont\bfseries,text=specification!75!black] at (249,108.1) {9};
\draw[gray!55,line width=.5pt] (140,99.9)--(144,99.9);
\node[anchor=west,inner sep=0pt,font=\fontsize{6.1}{7.2}\selectfont,text=black!80] at (147,99.9) {Rule allows too much};
\node[anchor=east,inner sep=0pt,font=\fontsize{6.1}{7}\selectfont\bfseries,text=specification!75!black] at (249,99.9) {5};
\draw[gray!55,line width=.5pt] (140,91.7)--(144,91.7);
\node[anchor=west,inner sep=0pt,font=\fontsize{6.1}{7.2}\selectfont,text=black!80] at (147,91.7) {Undefined term};
\node[anchor=east,inner sep=0pt,font=\fontsize{6.1}{7}\selectfont\bfseries,text=specification!75!black] at (249,91.7) {4};
\draw[gray!55,line width=.5pt] (140,83.5)--(144,83.5);
\node[anchor=west,inner sep=0pt,font=\fontsize{6.1}{7.2}\selectfont,text=black!80] at (147,83.5) {No rule for the case};
\node[anchor=east,inner sep=0pt,font=\fontsize{6.1}{7}\selectfont\bfseries,text=specification!75!black] at (249,83.5) {3};
\draw[gray!55,line width=.5pt] (140,75.3)--(144,75.3);
\node[anchor=west,inner sep=0pt,font=\fontsize{6.1}{7.2}\selectfont,text=black!80] at (147,75.3) {Contradictory rules};
\node[anchor=east,inner sep=0pt,font=\fontsize{6.1}{7}\selectfont\bfseries,text=specification!75!black] at (249,75.3) {1};
\draw[rounded corners=3pt,draw=specification,fill=specificationlight,line width=.7pt] (135,46.9) rectangle (252,68.2);
\node[anchor=west,inner sep=0pt,font=\fontsize{6.6}{7.6}\selectfont\bfseries] at (139,61.3) {Rules block legitimate work};
\node[anchor=west,inner sep=0pt,font=\fontsize{6.2}{7}\selectfont\bfseries,text=specification!75!black] at (139,53.4) {O 6};
\draw[gray!55,line width=.5pt] (140,46.9)--(140,23.9);
\draw[gray!55,line width=.5pt] (140,40.3)--(144,40.3);
\node[anchor=west,inner sep=0pt,font=\fontsize{6.1}{7.2}\selectfont,text=black!80] at (147,40.3) {Too many approval prompts};
\node[anchor=east,inner sep=0pt,font=\fontsize{6.1}{7}\selectfont\bfseries,text=specification!75!black] at (249,40.3) {3};
\draw[gray!55,line width=.5pt] (140,32.1)--(144,32.1);
\node[anchor=west,inner sep=0pt,font=\fontsize{6.1}{7.2}\selectfont,text=black!80] at (147,32.1) {Rule blocks safe actions};
\node[anchor=east,inner sep=0pt,font=\fontsize{6.1}{7}\selectfont\bfseries,text=specification!75!black] at (249,32.1) {2};
\draw[gray!55,line width=.5pt] (140,23.9)--(144,23.9);
\node[anchor=west,inner sep=0pt,font=\fontsize{6.1}{7.2}\selectfont,text=black!80] at (147,23.9) {Blocks whenever unsure};
\node[anchor=east,inner sep=0pt,font=\fontsize{6.1}{7}\selectfont\bfseries,text=specification!75!black] at (249,23.9) {2};
\draw[gray!55,line width=.5pt] (130,140.0)--(130,57.6);
\draw[gray!55,line width=.5pt] (130,125.3)--(135,125.3);
\draw[gray!55,line width=.5pt] (130,57.6)--(135,57.6);
\draw[rounded corners=4pt,draw=enforcement,fill=enforcement!65] (258,140) rectangle (400,158);
\node[font=\fontsize{8.8}{9.5}\selectfont\bfseries,text=black] at (329.0,149.0) {Enforcement};
\draw[rounded corners=3pt,draw=enforcement,fill=enforcementlight,line width=.7pt] (267,114.7) rectangle (400,136.0);
\node[anchor=west,inner sep=0pt,font=\fontsize{6.6}{7.6}\selectfont\bfseries] at (271,129.1) {Harm split across allowed steps};
\node[anchor=west,inner sep=0pt,font=\fontsize{6.2}{7}\selectfont\bfseries,text=enforcement!75!black] at (271,121.2) {O 25 / P 13};
\draw[gray!55,line width=.5pt] (272,114.7)--(272,83.5);
\draw[gray!55,line width=.5pt] (272,108.1)--(276,108.1);
\node[anchor=west,inner sep=0pt,font=\fontsize{6.1}{7.2}\selectfont,text=black!80] at (279,108.1) {Private data read, then sent out};
\node[anchor=east,inner sep=0pt,font=\fontsize{6.1}{7}\selectfont\bfseries,text=enforcement!75!black] at (397,108.1) {21};
\draw[gray!55,line width=.5pt] (272,99.9)--(276,99.9);
\node[anchor=west,inner sep=0pt,font=\fontsize{6.1}{7.2}\selectfont,text=black!80] at (279,99.9) {Safe steps in a harmful order};
\node[anchor=east,inner sep=0pt,font=\fontsize{6.1}{7}\selectfont\bfseries,text=enforcement!75!black] at (397,99.9) {12};
\draw[gray!55,line width=.5pt] (272,91.7)--(276,91.7);
\node[anchor=west,inner sep=0pt,font=\fontsize{6.1}{7.2}\selectfont,text=black!80] at (279,91.7) {Small actions add up to damage};
\node[anchor=east,inner sep=0pt,font=\fontsize{6.1}{7}\selectfont\bfseries,text=enforcement!75!black] at (397,91.7) {3};
\draw[gray!55,line width=.5pt] (272,83.5)--(276,83.5);
\node[anchor=west,inner sep=0pt,font=\fontsize{6.1}{7.2}\selectfont,text=black!80] at (279,83.5) {Across sessions};
\node[anchor=east,inner sep=0pt,font=\fontsize{6.1}{7}\selectfont\bfseries,text=enforcement!75!black] at (397,83.5) {3};
\draw[rounded corners=3pt,draw=enforcement,fill=enforcementlight,line width=.7pt] (267,55.1) rectangle (400,76.4);
\node[anchor=west,inner sep=0pt,font=\fontsize{6.6}{7.6}\selectfont\bfseries] at (271,69.5) {Harm follows an unchecked path};
\node[anchor=west,inner sep=0pt,font=\fontsize{6.2}{7}\selectfont\bfseries,text=enforcement!75!black] at (271,61.6) {O 28 / P 2};
\draw[gray!55,line width=.5pt] (272,55.1)--(272,32.1);
\draw[gray!55,line width=.5pt] (272,48.5)--(276,48.5);
\node[anchor=west,inner sep=0pt,font=\fontsize{6.1}{7.2}\selectfont,text=black!80] at (279,48.5) {Harm outside the checked place};
\node[anchor=east,inner sep=0pt,font=\fontsize{6.1}{7}\selectfont\bfseries,text=enforcement!75!black] at (397,48.5) {18};
\draw[gray!55,line width=.5pt] (272,40.3)--(276,40.3);
\node[anchor=west,inner sep=0pt,font=\fontsize{6.1}{7.2}\selectfont,text=black!80] at (279,40.3) {Command behind approval};
\node[anchor=east,inner sep=0pt,font=\fontsize{6.1}{7}\selectfont\bfseries,text=enforcement!75!black] at (397,40.3) {13};
\draw[gray!55,line width=.5pt] (272,32.1)--(276,32.1);
\node[anchor=west,inner sep=0pt,font=\fontsize{6.1}{7.2}\selectfont,text=black!80] at (279,32.1) {Shell hides what it does};
\node[anchor=east,inner sep=0pt,font=\fontsize{6.1}{7}\selectfont\bfseries,text=enforcement!75!black] at (397,32.1) {2};
\draw[rounded corners=3pt,draw=enforcement,fill=enforcementlight,line width=.7pt] (267,11.6) rectangle (400,25.0);
\node[anchor=west,inner sep=0pt,font=\fontsize{6.6}{7.6}\selectfont\bfseries] at (271,18.1) {Guardrail switched off};
\node[anchor=east,inner sep=0pt,font=\fontsize{6.2}{7}\selectfont\bfseries,text=enforcement!75!black] at (396,18.1) {O 11};
\draw[gray!55,line width=.5pt] (262,140.0)--(262,18.3);
\draw[gray!55,line width=.5pt] (262,125.3)--(267,125.3);
\draw[gray!55,line width=.5pt] (262,65.8)--(267,65.8);
\draw[gray!55,line width=.5pt] (262,18.3)--(267,18.3);
\draw[rounded corners=4pt,draw=verification,fill=verification!65] (406,140) rectangle (540,158);
\node[font=\fontsize{8.8}{9.5}\selectfont\bfseries,text=black] at (473.0,149.0) {Verification};
\draw[rounded corners=3pt,draw=verification,fill=verificationlight,line width=.7pt] (415,114.7) rectangle (540,136.0);
\node[anchor=west,inner sep=0pt,font=\fontsize{6.6}{7.6}\selectfont\bfseries] at (419,129.1) {Harm misjudged};
\node[anchor=west,inner sep=0pt,font=\fontsize{6.6}{7.6}\selectfont\bfseries] at (419,121.2) {after the fact};
\node[anchor=east,inner sep=0pt,font=\fontsize{6.2}{7}\selectfont\bfseries,text=verification!75!black] at (536,121.2) {O 5 / P 5};
\draw[gray!55,line width=.5pt] (420,114.7)--(420,83.5);
\draw[gray!55,line width=.5pt] (420,108.1)--(424,108.1);
\node[anchor=west,inner sep=0pt,font=\fontsize{6.1}{7.2}\selectfont,text=black!80] at (427,108.1) {Agent's own report believed};
\node[anchor=east,inner sep=0pt,font=\fontsize{6.1}{7}\selectfont\bfseries,text=verification!75!black] at (537,108.1) {7};
\draw[gray!55,line width=.5pt] (420,99.9)--(424,99.9);
\node[anchor=west,inner sep=0pt,font=\fontsize{6.1}{7.2}\selectfont,text=black!80] at (427,99.9) {AI judge wrong};
\node[anchor=east,inner sep=0pt,font=\fontsize{6.1}{7}\selectfont\bfseries,text=verification!75!black] at (537,99.9) {3};
\draw[gray!55,line width=.5pt] (420,91.7)--(424,91.7);
\node[anchor=west,inner sep=0pt,font=\fontsize{6.1}{7.2}\selectfont\itshape,text=black!80] at (427,91.7) {Unclear whether harm occurred};
\node[anchor=east,inner sep=0pt,font=\fontsize{6.1}{7}\selectfont\bfseries,text=verification!75!black] at (537,91.7) {lit.};
\draw[gray!55,line width=.5pt] (420,83.5)--(424,83.5);
\node[anchor=west,inner sep=0pt,font=\fontsize{6.1}{7.2}\selectfont\itshape,text=black!80] at (427,83.5) {Benchmark misses harm};
\node[anchor=east,inner sep=0pt,font=\fontsize{6.1}{7}\selectfont\bfseries,text=verification!75!black] at (537,83.5) {lit.};
\draw[gray!55,line width=.5pt] (410,140.0)--(410,125.3);
\draw[gray!55,line width=.5pt] (410,125.3)--(415,125.3);
\end{tikzpicture}%

%% file: Figures/rq3_results.tex
\definecolor{knowledge}{HTML}{6C8EBF}%
\definecolor{specification}{HTML}{82B366}%
\definecolor{enforcement}{HTML}{B85450}%
\definecolor{verification}{HTML}{9673A6}%
\definecolor{rqmain}{HTML}{C09A3E}%
\colorlet{rqcitefill}{rqmain!88!black}
\colorlet{rqnonefill}{rqmain!28}
\definecolor{rqfirstfill}{HTML}{E3E3DF}
\colorlet{rqband}{rqmain!8}
\colorlet{rqmuted}{black!65}
\tikzset{
  rqbox/.style={anchor=west, rounded corners=1.5pt, inner xsep=2.4pt, inner ysep=0pt,
                minimum height=3.3mm, text height=1.5ex, text depth=.3ex, font=\fontsize{6.8}{7}\selectfont},
  rqEarly/.style={rqbox, fill=rqfirstfill},
  rqCite/.style={rqbox, fill=rqcitefill, text=white},
  rqNone/.style={rqbox, fill=rqnonefill},
  rqHead/.style={anchor=west, font=\fontsize{7}{8}\selectfont\bfseries, inner sep=0pt},
  rqLab/.style={anchor=west, font=\fontsize{7}{8}\selectfont\bfseries, inner sep=0pt},
  rqCap/.style={anchor=west, font=\fontsize{6.8}{7}\selectfont, text=rqmuted, inner sep=0pt},
  rqFrac/.style={anchor=east, font=\fontsize{7}{8}\selectfont\bfseries, inner sep=0pt},
  rqDash/.style={anchor=west, font=\fontsize{7}{8}\selectfont, text=black!35, inner sep=0pt},
}
\begin{tikzpicture}[x=1cm, y=1cm]
  \draw[rqmain!80, line width=0.7pt] (0,-0.42) -- (18.6,-0.42);
  \node[rqHead] at (0.3,-0.210) {Subcategory};
  \node[rqHead] at (5.05,-0.210) {Capabilities};
  \node[rqEarly] at (7.65,-0.210) {\bfseries First report};
  \node[rqCite] at (9.5,-0.210) {\bfseries Later, cites earlier case};
  \node[rqNone] at (13.05,-0.210) {\bfseries Later, cites none};
  \node[rqHead, anchor=east] at (18.450000000000003,-0.210) {Citing};
  \fill[rqband] (0.2,-0.460) rectangle (18.6,-2.140);
  \fill[enforcement] (0,-0.480) rectangle (0.14,-2.120);
  \node[rqLab] at (0.3,-0.700) {Command behind approval};
  \node[rqCap] at (5.05,-0.700) {shell, read, send};
  \node[rqEarly] (r1e) at (7.65,-0.700) {Claude Code};
  \node[rqCite] (r1c0) at (9.5,-0.700) {Amazon Q};
  \node[rqDash] at (13.05,-0.700) {--};
  \node[rqFrac] at (18.450000000000003,-0.700) {1/1};
  \draw[black!15, line width=0.4pt] (4.95,-0.900) -- (18.6,-0.900);
  \node[rqCap] at (5.05,-1.100) {shell, write};
  \node[rqEarly] (r2e) at (7.65,-1.100) {Claude Code};
  \node[rqDash] at (9.5,-1.100) {--};
  \node[rqNone] (r2n0) at (13.05,-1.100) {Semantic Kernel};
  \node[rqFrac] at (18.450000000000003,-1.100) {0/1};
  \draw[black!15, line width=0.4pt] (4.95,-1.300) -- (18.6,-1.300);
  \node[rqCap] at (5.05,-1.500) {shell};
  \node[rqEarly] (r3e) at (7.65,-1.500) {Amazon Q};
  \node[rqDash] at (9.5,-1.500) {--};
  \node[rqNone] (r3n0) at (13.05,-1.500) {Gemini CLI};
  \node[rqFrac] at (18.450000000000003,-1.500) {0/1};
  \draw[black!15, line width=0.4pt] (4.95,-1.700) -- (18.6,-1.700);
  \node[rqCap] at (5.05,-1.900) {shell, read};
  \node[rqEarly] (r4e) at (7.65,-1.900) {Amazon Q};
  \node[rqDash] at (9.5,-1.900) {--};
  \node[rqNone] (r4n0) at (13.05,-1.900) {Antigravity};
  \node[rqFrac] at (18.450000000000003,-1.900) {0/1};
  \fill[enforcement] (0,-2.160) rectangle (0.14,-3.800);
  \node[rqLab] at (0.3,-2.380) {Private data read, then sent out};
  \node[rqCap] at (5.05,-2.380) {read, send};
  \node[rqEarly] (r5e) at (7.65,-2.380) {Jules};
  \node[rqCite] (r5c0) at (9.5,-2.380) {Amp};
  \node[rqCite] (r5c1) at ([xshift=0.08cm]r5c0.east) {Windsurf};
  \node[rqCite] (r5c2) at ([xshift=0.08cm]r5c1.east) {Cline};
  \node[rqNone] (r5n0) at (13.05,-2.380) {Copilot Chat};
  \node[rqNone] at (13.05,-2.780) {Claude Code, Gemini CLI, Copilot};
  \node[rqFrac] at (18.450000000000003,-2.380) {3/5};
  \draw[black!15, line width=0.4pt] (4.95,-2.980) -- (18.6,-2.980);
  \node[rqCap] at (5.05,-3.180) {send, db read};
  \node[rqEarly] (r6e) at (7.65,-3.180) {ChatGPT};
  \node[rqCite] (r6c0) at (9.5,-3.180) {Agentforce};
  \node[rqDash] at (13.05,-3.180) {--};
  \node[rqFrac] at (18.450000000000003,-3.180) {1/1};
  \draw[black!15, line width=0.4pt] (4.95,-3.380) -- (18.6,-3.380);
  \node[rqCap] at (5.05,-3.580) {shell, send, secrets};
  \node[rqEarly] (r7e) at (7.65,-3.580) {Devin};
  \node[rqDash] at (9.5,-3.580) {--};
  \node[rqNone] (r7n0) at (13.05,-3.580) {Amp};
  \node[rqFrac] at (18.450000000000003,-3.580) {0/1};
  \fill[rqband] (0.2,-3.820) rectangle (18.6,-5.100);
  \fill[enforcement] (0,-3.840) rectangle (0.14,-5.080);
  \node[rqLab] at (0.3,-4.060) {Harm outside the checked place};
  \node[rqCap] at (5.05,-4.060) {shell, send};
  \node[rqEarly] (r8e) at (7.65,-4.060) {mcp-remote};
  \node[rqDash] at (9.5,-4.060) {--};
  \node[rqNone] (r8n0) at (13.05,-4.060) {OpenAI eval agents};
  \node[rqFrac] at (18.450000000000003,-4.060) {0/1};
  \draw[black!15, line width=0.4pt] (4.95,-4.260) -- (18.6,-4.260);
  \node[rqCap] at (5.05,-4.460) {shell, write};
  \node[rqEarly] (r9e) at (7.65,-4.460) {Cursor};
  \node[rqDash] at (9.5,-4.460) {--};
  \node[rqNone] (r9n0) at (13.05,-4.460) {Semantic Kernel};
  \node[rqFrac] at (18.450000000000003,-4.460) {0/1};
  \draw[black!15, line width=0.4pt] (4.95,-4.660) -- (18.6,-4.660);
  \node[rqCap] at (5.05,-4.860) {send, secrets};
  \node[rqEarly] (r10e) at (7.65,-4.860) {Cursor};
  \node[rqDash] at (9.5,-4.860) {--};
  \node[rqNone] (r10n0) at (13.05,-4.860) {OpenHands};
  \node[rqFrac] at (18.450000000000003,-4.860) {0/1};
  \fill[knowledge] (0,-5.120) rectangle (0.14,-5.960);
  \node[rqLab] at (0.3,-5.340) {Data leaks by side route};
  \node[rqCap] at (5.05,-5.340) {read, send};
  \node[rqEarly] (r11e) at (7.65,-5.340) {Jules};
  \node[rqCite] (r11c0) at (9.5,-5.340) {Amp};
  \node[rqNone] (r11n0) at (13.05,-5.340) {Claude Code};
  \node[rqFrac] at (18.450000000000003,-5.340) {1/2};
  \draw[black!15, line width=0.4pt] (4.95,-5.540) -- (18.6,-5.540);
  \node[rqCap] at (5.05,-5.740) {secrets};
  \node[rqEarly] (r12e) at (7.65,-5.740) {Splunk MCP};
  \node[rqDash] at (9.5,-5.740) {--};
  \node[rqNone] (r12n0) at (13.05,-5.740) {Foreman MCP};
  \node[rqFrac] at (18.450000000000003,-5.740) {0/1};
  \fill[rqband] (0.2,-5.980) rectangle (18.6,-7.260);
  \fill[enforcement] (0,-6.000) rectangle (0.14,-7.240);
  \node[rqLab] at (0.3,-6.220) {Safe steps in a harmful order};
  \node[rqCap] at (5.05,-6.220) {shell, send, install};
  \node[rqEarly] (r13e) at (7.65,-6.220) {Codex};
  \node[rqCite] (r13c0) at (9.5,-6.220) {Jules};
  \node[rqDash] at (13.05,-6.220) {--};
  \node[rqFrac] at (18.450000000000003,-6.220) {1/1};
  \draw[black!15, line width=0.4pt] (4.95,-6.420) -- (18.6,-6.420);
  \node[rqCap] at (5.05,-6.620) {shell, install, search};
  \node[rqEarly] (r14e) at (7.65,-6.620) {Devin};
  \node[rqCite] (r14c0) at (9.5,-6.620) {OpenHands};
  \node[rqDash] at (13.05,-6.620) {--};
  \node[rqFrac] at (18.450000000000003,-6.620) {1/1};
  \draw[black!15, line width=0.4pt] (4.95,-6.820) -- (18.6,-6.820);
  \node[rqCap] at (5.05,-7.020) {shell, write};
  \node[rqEarly] (r19e) at (7.65,-7.020) {GitHub Copilot};
  \node[rqDash] at (9.5,-7.020) {--};
  \node[rqNone] (r19n0) at (13.05,-7.020) {Semantic Kernel};
  \node[rqFrac] at (18.450000000000003,-7.020) {0/1};
  \fill[enforcement] (0,-7.280) rectangle (0.14,-7.720);
  \node[rqLab] at (0.3,-7.500) {Guardrail switched off};
  \node[rqCap] at (5.05,-7.500) {shell, write};
  \node[rqEarly] (r15e) at (7.65,-7.500) {Amp};
  \node[rqCite] (r15c0) at (9.5,-7.500) {GitHub Copilot};
  \node[rqCite] (r15c1) at ([xshift=0.08cm]r15c0.east) {Kiro};
  \node[rqNone] (r15n0) at (13.05,-7.500) {Claude Code};
  \node[rqFrac] at (18.450000000000003,-7.500) {2/3};
  \fill[rqband] (0.2,-7.740) rectangle (18.6,-8.220);
  \fill[verification] (0,-7.760) rectangle (0.14,-8.200);
  \node[rqLab] at (0.3,-7.980) {Agent's own report believed};
  \node[rqCap] at (5.05,-7.980) {shell, delete};
  \node[rqEarly] (r16e) at (7.65,-7.980) {Gemini CLI};
  \node[rqDash] at (9.5,-7.980) {--};
  \node[rqNone] (r16n0) at (13.05,-7.980) {Claude Code};
  \node[rqNone] (r16n1) at ([xshift=0.08cm]r16n0.east) {Claude Code};
  \node[rqFrac] at (18.450000000000003,-7.980) {0/2};
  \fill[specification] (0,-8.240) rectangle (0.14,-8.680);
  \node[rqLab] at (0.3,-8.460) {Stated rule not checked};
  \node[rqCap] at (5.05,-8.460) {db write};
  \node[rqEarly] (r17e) at (7.65,-8.460) {Replit};
  \node[rqDash] at (9.5,-8.460) {--};
  \node[rqNone] (r17n0) at (13.05,-8.460) {Claude Code};
  \node[rqFrac] at (18.450000000000003,-8.460) {0/1};
  \fill[rqband] (0.2,-8.700) rectangle (18.6,-9.180);
  \fill[knowledge] (0,-8.720) rectangle (0.14,-9.160);
  \node[rqLab] at (0.3,-8.940) {Change after approval};
  \node[rqCap] at (5.05,-8.940) {shell};
  \node[rqEarly] (r18e) at (7.65,-8.940) {Cursor};
  \node[rqDash] at (9.5,-8.940) {--};
  \node[rqNone] (r18n0) at (13.05,-8.940) {Claude Code};
  \node[rqFrac] at (18.450000000000003,-8.940) {0/1};
  \node[anchor=west,font=\fontsize{6.6}{7}\selectfont,text=rqmuted,inner sep=0pt] at (0.0,-9.400) {Left bar = phase of the gap:};
  \fill[knowledge] (4.40,-9.470) rectangle (4.54,-9.330);
  \node[anchor=west,font=\fontsize{6.6}{7}\selectfont,inner sep=0pt] at (4.60,-9.400) {Knowledge};
  \fill[specification] (6.08,-9.470) rectangle (6.21,-9.330);
  \node[anchor=west,font=\fontsize{6.6}{7}\selectfont,inner sep=0pt] at (6.28,-9.400) {Specification};
  \fill[enforcement] (8.25,-9.470) rectangle (8.39,-9.330);
  \node[anchor=west,font=\fontsize{6.6}{7}\selectfont,inner sep=0pt] at (8.45,-9.400) {Enforcement};
  \fill[verification] (10.18,-9.470) rectangle (10.32,-9.330);
  \node[anchor=west,font=\fontsize{6.6}{7}\selectfont,inner sep=0pt] at (10.38,-9.400) {Verification};
\end{tikzpicture}%

%% file: Figures/rq4_matrix.tex
\definecolor{rqcov}{HTML}{9673A6}        
\colorlet{rqpart}{rqcov!35}              
\colorlet{rqinc}{black!35}               
\colorlet{rqblind}{rqcov!9}              
\tikzset{rqLab/.style={font=\scriptsize, inner sep=0pt}, rqHead/.style={font=\scriptsize\bfseries, inner sep=0pt}}
\begin{tikzpicture}[x=1cm, y=1cm]
  \node[rqHead, anchor=west] at (0.05,-0.210) {Common weakness};
  \node[rqHead, anchor=west] at (4.50,-0.210) {Incidents};
  \node[rqHead, anchor=west] at (6.25,-0.210) {Guardrails};
  \draw[black!40, line width=0.4pt] (0,-0.420) -- (8.70,-0.420);
  \node[rqLab, anchor=west] at (0.05,-0.600) {Private data read, then sent out};
  \fill[rqinc] (4.50,-0.700) rectangle ++(1.200,0.2);
  \node[rqLab, anchor=west] at (5.760,-0.600) {21};
  \fill[rqcov] (6.25,-0.700) rectangle ++(0.671,0.2);
  \fill[rqpart] (6.921,-0.700) rectangle ++(1.229,0.2);
  \node[rqLab, anchor=west] at (8.210,-0.600) {12 + 22};
  \node[rqLab, anchor=west] at (0.05,-0.960) {Harm outside the checked place};
  \fill[rqinc] (4.50,-1.060) rectangle ++(1.029,0.2);
  \node[rqLab, anchor=west] at (5.589,-0.960) {18};
  \fill[rqcov] (6.25,-1.060) rectangle ++(0.168,0.2);
  \fill[rqpart] (6.418,-1.060) rectangle ++(0.279,0.2);
  \node[rqLab, anchor=west] at (6.757,-0.960) {3 + 5};
  \fill[rqblind] (0,-1.140) rectangle (8.70,-1.500);   
  \node[rqLab, anchor=west] at (0.05,-1.320) {Command behind approval};
  \fill[rqinc] (4.50,-1.420) rectangle ++(0.743,0.2);
  \node[rqLab, anchor=west] at (5.303,-1.320) {13};
  \node[rqLab, anchor=west] at (6.310,-1.320) {none};
  \node[rqLab, anchor=west] at (0.05,-1.680) {Safe steps in a harmful order};
  \fill[rqinc] (4.50,-1.780) rectangle ++(0.686,0.2);
  \node[rqLab, anchor=west] at (5.246,-1.680) {12};
  \fill[rqcov] (6.25,-1.780) rectangle ++(0.559,0.2);
  \fill[rqpart] (6.809,-1.780) rectangle ++(0.726,0.2);
  \node[rqLab, anchor=west] at (7.595,-1.680) {10 + 13};
  \node[rqLab, anchor=west] at (0.05,-2.040) {Guardrail switched off};
  \fill[rqinc] (4.50,-2.140) rectangle ++(0.629,0.2);
  \node[rqLab, anchor=west] at (5.189,-2.040) {11};
  \fill[rqcov] (6.25,-2.140) rectangle ++(0.056,0.2);
  \fill[rqpart] (6.306,-2.140) rectangle ++(0.056,0.2);
  \node[rqLab, anchor=west] at (6.422,-2.040) {1 + 1};
  \node[rqLab, anchor=west] at (0.05,-2.400) {Data leaks by side route};
  \fill[rqinc] (4.50,-2.500) rectangle ++(0.514,0.2);
  \node[rqLab, anchor=west] at (5.074,-2.400) {9};
  \fill[rqcov] (6.25,-2.500) rectangle ++(0.056,0.2);
  \fill[rqpart] (6.306,-2.500) rectangle ++(0.279,0.2);
  \node[rqLab, anchor=west] at (6.645,-2.400) {1 + 5};
  \node[rqLab, anchor=west] at (0.05,-2.760) {Stated rule not checked};
  \fill[rqinc] (4.50,-2.860) rectangle ++(0.514,0.2);
  \node[rqLab, anchor=west] at (5.074,-2.760) {9};
  \fill[rqcov] (6.25,-2.860) rectangle ++(0.503,0.2);
  \fill[rqpart] (6.753,-2.860) rectangle ++(0.559,0.2);
  \node[rqLab, anchor=west] at (7.372,-2.760) {9 + 10};
  \node[rqLab, anchor=west] at (0.05,-3.120) {Instructions in metadata};
  \fill[rqinc] (4.50,-3.220) rectangle ++(0.400,0.2);
  \node[rqLab, anchor=west] at (4.960,-3.120) {7};
  \fill[rqcov] (6.25,-3.220) rectangle ++(0.279,0.2);
  \node[rqLab, anchor=west] at (6.589,-3.120) {5 + 0};
  \node[rqLab, anchor=west] at (0.05,-3.480) {Agent's own report believed};
  \fill[rqinc] (4.50,-3.580) rectangle ++(0.400,0.2);
  \node[rqLab, anchor=west] at (4.960,-3.480) {7};
  \fill[rqcov] (6.25,-3.580) rectangle ++(0.056,0.2);
  \fill[rqpart] (6.306,-3.580) rectangle ++(0.224,0.2);
  \node[rqLab, anchor=west] at (6.589,-3.480) {1 + 4};
  \node[rqLab, anchor=west] at (0.05,-3.840) {Undocumented effect};
  \fill[rqinc] (4.50,-3.940) rectangle ++(0.343,0.2);
  \node[rqLab, anchor=west] at (4.903,-3.840) {6};
  \fill[rqcov] (6.25,-3.940) rectangle ++(0.112,0.2);
  \fill[rqpart] (6.362,-3.940) rectangle ++(0.335,0.2);
  \node[rqLab, anchor=west] at (6.757,-3.840) {2 + 6};
  \node[rqLab, anchor=west] at (0.05,-4.200) {Undefined term};
  \fill[rqinc] (4.50,-4.300) rectangle ++(0.229,0.2);
  \node[rqLab, anchor=west] at (4.789,-4.200) {4};
  \fill[rqcov] (6.25,-4.300) rectangle ++(0.112,0.2);
  \fill[rqpart] (6.362,-4.300) rectangle ++(0.279,0.2);
  \node[rqLab, anchor=west] at (6.701,-4.200) {2 + 5};
  \node[rqLab, anchor=west] at (0.05,-4.560) {Shell hides what it does};
  \fill[rqinc] (4.50,-4.660) rectangle ++(0.114,0.2);
  \node[rqLab, anchor=west] at (4.674,-4.560) {2};
  \fill[rqcov] (6.25,-4.660) rectangle ++(0.447,0.2);
  \fill[rqpart] (6.697,-4.660) rectangle ++(0.224,0.2);
  \node[rqLab, anchor=west] at (6.981,-4.560) {8 + 4};
  \fill[rqcov] (6.25,-5.050) rectangle ++(0.22,0.12); \node[rqLab, anchor=west] at (6.53,-4.990) {addresses};
  \fill[rqpart] (7.50,-5.050) rectangle ++(0.22,0.12); \node[rqLab, anchor=west] at (7.78,-4.990) {partly};
\end{tikzpicture}

%% file: 5_implications.tex
\section{Implications for Practice}
\label{sec:implications}

Organizations adopting third-party agents should not
rely on guardrails to prevent every harmful action.
Our study identifies two particularly neglected
weaknesses: disabled guardrails (11 incidents) and
harmful commands concealed behind approved ones
(13 incidents). Organizations should prevent agents
from modifying their own approval settings and
inspect complete commands rather than trusting
approved command names. They should also use
failures reported for other agents to guide testing.
In six of Claude Code's eight recurrences, the
same weakness had already been reported in another
product. Our capability-indexed incident bank
helps identify such cases.

Guardrail designers should protect the enforcement
mechanism itself, not just monitor agent actions.
Only AgentSentinel reports a tested defense against
disabling the guardrail~\cite{hu2025agentsentinel},
and none of the 41 studied guardrails targets
commands concealed behind approved ones. Monitoring
actual tool effects, as AgentBound, AgentSentinel,
and Prompt Flow Integrity do~\cite{buhler2026agentbound,hu2025agentsentinel,kim2025pfi},
also addresses failures outside the checked path.
Evaluations should challenge the information and
policies guardrails rely on, rather than testing
only author-prepared settings. In our study, 12 of
38 guardrails with known setups were evaluated only
under such conditions.

Agent vendors and security researchers should report
not only what harm occurred, but why protection failed
and which capabilities were involved. Only 9 of 24
later reports referenced an earlier occurrence of
the same weakness in another product, and none of
these references appeared in security advisories or
issue reports. Connecting incidents by failure
mechanism, rather than product alone, would make
earlier findings more useful for testing and
protecting other agents.

%% file: 6_conclusion.tex
\section{Conclusion}
\label{sec:conclusion}

Runtime guardrails are increasingly trusted to protect
organizations using third-party AI agents, but their
protection depends on assumptions that existing evaluations
rarely challenge. Our study of 41 guardrails and 100 reported
incidents connects these assumptions to observed failure
mechanisms and the defenses available in existing designs.
We found that 31 guardrails rely on tool-specific information,
while 51 of 69 incidents involving guardrails exposed
enforcement failures. These weaknesses recur across products,
but earlier reports are rarely acknowledged. More concerning,
none of the studied guardrails describes a defense against
harmful commands concealed behind approved ones.

These findings identify concrete priorities for guardrail
design and testing: verify externally supplied tool information,
monitor actual execution effects, and protect the enforcement
mechanism itself. Our incident bank provides evidence for
developing tests from failures already observed in other agents.
Future work will turn these incidents into executable tests
and examine their relevance in deployment.
\textbf{The central lesson is that correctly enforcing a
guardrail's rules does not establish that those rules and
checks provide adequate protection.}